\documentclass[11pt]{elsarticle}
\usepackage[margin=1in]{geometry}

\usepackage{graphicx}
\usepackage{amsmath,amssymb}
\usepackage{booktabs}
\usepackage{siunitx}
\usepackage[hidelinks]{hyperref}
\usepackage{xcolor}
\graphicspath{{paper_figures/}}

\begin{document}
\begin{frontmatter}

\date{}
\title{Field measurements of the airborne noise footprint beneath two
multi-megawatt wind turbines: implications for air-to-water sound
transmission in offshore wind}


\author[1,2,3]{Zhenye Sun}
\author[1]{Weijun Zhu}
\author[1]{Wen Zhong Shen}
\author[3]{Eoin King}
\author[2,4]{Esteban Ferrer\corref{cor1}}
\cortext[cor1]{Corresponding author}
\ead{esteban.ferrer@upm.es}%

\affiliation[1]{School of Electrical Energy and Power Engineering, Yangzhou University, Yangzhou, Jiangsu Province, China}  
\affiliation[2]{organization={ETSIAE-UPM-School of Aeronautics, Universidad Politécnica de Madrid},
            addressline={Plaza Cardenal Cisneros 3}, 
            postcode={28040},
            city={Madrid},
            country={Spain}}
\affiliation[3]{organization={University of Galway},
            addressline={University Road},
            postcode={H91 TK33},
            city={Galway},
            country={Ireland}}
\affiliation[4]{organization={Center for Computational Simulation, Universidad Politécnica de Madrid},
            addressline={Campus de Montegancedo, Boadilla del Monte}, 
            postcode={28660},
            city={Madrid},
            country={Spain}}

\begin{abstract}
Airborne noise from offshore wind turbines enters the sea only within a narrow
cone about the vertical, through the surface close beneath the rotor, where it
may affect marine life. Turbine noise is measured at a single microphone
downwind of the rotor (IEC~61400--11), which does not resolve the sound field
beneath the rotor. We map this field, not measured before, below a \SI{2}{MW}
turbine with a $4\times3$ grid of ground microphones and below a
\SI{7.15}{MW} turbine with five stations on both sides of the tower. On both
turbines the level is lowest in the rotor plane and grows downstream; it
fluctuates at the blade-passing frequency, and its maximum travels across the
ground with the blades. The modulation depth reaches \SI{4}{dB} and,
downstream, is \SI{3.7}{dB} under the descending blades against \SI{1.0}{dB}
under the ascending blades. Transmitted through a flat sea surface with a
ray-tracing solver, the measured levels give \SI{84}{dB} (\SI{2}{MW}) and
\SI{96}{dB} (\SI{7.15}{MW}) re \SI{1}{\micro\pascal} at \SI{10}{m} depth
beneath the tower. Beneath the larger turbine the spectrum lies up to
\SI{28}{dB} above the hearing threshold of low-frequency cetaceans and exceeds
those of seals, herring and cod; beneath the smaller, mainly two tones do.
Dolphin and porpoise thresholds are not reached below \SI{2}{kHz}. A sand
seabed raises the level by \SIrange{13}{18}{dB} \SIrange{200}{300}{m}
downstream. The airborne path should be included in assessments of operational
noise from large offshore turbines.
\end{abstract}

\begin{keyword}
offshore wind turbine noise \sep underwater noise \sep air-to-water sound
transmission \sep amplitude modulation \sep trailing-edge noise \sep
marine mammal hearing
\end{keyword}
\end{frontmatter}

\section{Introduction}
Offshore wind energy is expanding rapidly, both in the number of
installations and in the size of the individual machines, which has grown
from \SI{450}{kW} turbines with a \SI{35}{m} rotor at the first offshore
wind farm (Vindeby, Denmark, 1991)~\cite{Barthelmie2003,TethysVindeby}
to \SI{15}{MW} turbines with a \SI{236}{m} rotor in current offshore
wind farms~\cite{OWbiz2026turbines}, while a \SI{26}{MW} offshore turbine
prototype with a \SI{310}{m} rotor was installed for testing in
2025~\cite{OWbiz2025Dongfang}. Because turbines operate for \SIrange{20}{30}{years}, their operational
noise is a long-term continuous addition to underwater sound, and its
possible effect on fish and marine mammals has become a recurring
question in environmental impact assessment~\cite{tougaard2009,tougaard2020,stober2021}.

Most of what is known about the underwater noise of operating turbines comes
from hydrophone measurements close to the foundations. Madsen
et~al.\ \cite{madsen2006} reviewed the early data, from turbines of up to
about \SI{2}{MW}, and concluded that the operational levels are low and
unlikely to impair hearing, the extent of any impact zone depending on the
low-frequency hearing of the species, on the propagation conditions and on
competing sources such as shipping. Tougaard et~al.\ \cite{tougaard2009}
measured three types of turbines (\SIlist{0.45;0.55;2}{MW}) and derived
impact zones for harbour porpoises and harbour seals, and a later
compilation of measurements from turbines of \SIrange{0.2}{6.15}{MW}
\cite{tougaard2020} found source levels at least \SIrange{10}{20}{dB} below
those of ships in the same frequency range, with the received level governed
mainly by distance and only weakly by wind speed and turbine size, while the
cumulative contribution of a large farm could still raise levels a few
kilometres away under quiet ambient conditions. Wahlberg and Westerberg
\cite{wahlberg2005} examined the sound of \SIrange{0.2}{1.5}{MW} turbines
from the standpoint of fish hearing and behaviour, and St\"ober and Thomsen
\cite{stober2021} extrapolated the measured trend to \SI{10}{MW} to ask how
larger turbines could change the assessment. In all of these studies the
noise is attributed to the drivetrain: vibration of the gears and generator
in the nacelle, transmitted through the tower and radiated into the water by
the foundation, with its energy concentrated below about \SI{1}{kHz} in
strong tonal components \cite{madsen2006,tougaard2020}. These measurements,
however, come from turbines of at most \SI{6.15}{MW}, nearly all with
gearboxes, and from hydrophones that record the sound radiated by the
foundation rather than the sound that crosses the sea surface. The turbines
now being installed are larger and increasingly direct-drive: the move to
direct drive is expected to lower the drivetrain noise by about
\SI{10}{dB} \cite{stober2021}, whereas the aerodynamic noise of the blades
grows with rotor size and tip speed \cite{botero2026}, so the airborne
contribution may become relatively more important for the largest machines.

\begin{figure}[t]
  \centering
  \includegraphics[width=0.9\textwidth]{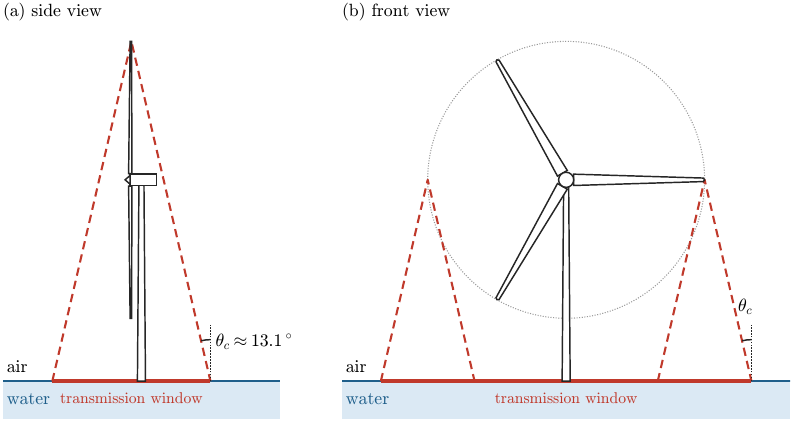}
\caption{Only airborne sound that reaches the sea surface within
$\theta_c=\arcsin(c_a/c_w)\approx\SI{13.1}{\degree}$ of the vertical is
transmitted into the water, so the noise of an offshore turbine enters the
sea through a limited area of the surface beneath the rotor. (a)~Side view,
for a source at the upper blade tip; (b)~front view, for sources at the
blade tips on either side of the hub; as the blades rotate, the sources
sweep the whole window between the two cones. Drawn to scale for the
\SI{7.15}{MW} turbine ($H=\SI{160}{m}$, $R=\SI{110}{m}$).}
  \label{fig:snellcone}
\end{figure}

For this reason, the \emph{airborne} path has received attention only
recently: the broadband aerodynamic noise of the blades (mainly trailing-edge noise) is radiated into the
air, reaches the sea surface, and part of it crosses into the water. The
physics of this crossing is classical. Because the speed of sound in water
is about 4.4 times that in air, Snell's law confines transmission to a cone
of half-angle $\theta_c \approx \SI{13.1}{\degree}$ about the surface normal,
and the large impedance contrast further reduces the transmitted intensity. Figure~\ref{fig:snellcone} shows what this means for the \SI{7.15}{MW}
turbine studied here. Seen from the side (Fig.~\ref{fig:snellcone}a), sound radiated from the
upper part of the rotor reaches the water only through a strip of the
surface that extends about \SI{63}{m} on either side of the rotor plane;
seen from the front (Fig.~\ref{fig:snellcone}b), sources at the blade tips
at hub height reach it up to about \SI{147}{m} on each side of the tower, and the rotating blades sweep the whole window
between them. Sound that meets the surface outside this window, including
most of the noise radiated towards the horizon and hence the sound
received at the downwind reference position of IEC~61400--11
\cite{iec61400}, is reflected back into the air. The airborne noise that
enters the sea is therefore the sound that arrives at the surface close
beneath the rotor, a region that standard measurements do not sample.
Ray-theory solutions for a point source above a flat surface
\cite{hudimac1957,urick} show that the underwater field is fed almost
entirely by the steep, near-vertical part of the airborne emission.
Normal-mode theory extended this analysis to shallow-water waveguides
\cite{chapman1990normal}, standard underwater-acoustic codes were shown to
model the transmitted field \cite{chapman1992modeling}, Medwin and Hagy
formulated transmission through a statistically rough interface
\cite{medwin1972helmholtz}, and Godin reviewed the problem as a whole
\cite{godin2008sound}.

Applied to offshore wind turbines, this theory has produced a small but
rapidly growing body of work. Botero-Bol\'{i}var et~al.\ \cite{botero2026}
coupled a blade-element-momentum/Amiet prediction of the rotor noise with
plane-wave transmission across the interface to quantify the underwater
footprint of the aerodynamic noise of \SI{5}{MW}, \SI{10}{MW} and
\SI{22}{MW} turbines, alone and in wind farms. The levels of a single
turbine exceeded the hearing threshold of low-frequency cetaceans between
\SI{0.1}{kHz} and \SI{1}{kHz}, and at farm scale the noise could become
audible to further hearing groups up to \SI{10}{kHz}. De~Frutos
et~al.\ \cite{defrutos2026} then examined individual pitch control as a
means of reducing this noise. We have also developed a two-medium
ray-tracing solver, STRAWTS, for the problem. In \cite{sun_dg} we coupled a
high-order discontinuous-Galerkin large-eddy simulation of the wake of the
DTU \SI{10}{MW} turbine with finite-width geometrical-beam ray tracing.
Refraction in the wake bends rays that would otherwise miss the
transmission cone down onto the sea surface a few tens of metres
downstream; sea-surface waves move these transmission windows farther
downstream and widen them. Both effects raise the far-field underwater
level, and a reflecting seabed raises it further. In \cite{sun_airwater} we
introduced phase-resolved wave profiles and an elastic seabed for
\SI{10}{MW} and \SI{22}{MW} turbines in \SI{40}{m} of water. The level
changed strongly with the phase of the surface wave within one wave period,
the phase-averaged level exceeded the flat-surface prediction, and the type
of seabed changed the band-integrated levels markedly.

All of these studies are predictive. Experimental evidence on air-to-water
transmission is scarce and comes from controlled airborne sources, not
from wind turbines. Lubard and Hurdle \cite{lubard1976experimental}
measured transmission into a wind-roughened sea and found more energy
below the surface than smooth-surface theory predicts, particularly for
sound arriving at small grazing angles, close to the horizontal, which a
flat surface would hardly transmit. For operating turbines, the airborne
contribution has not been separated from the structure-borne sound in
hydrophone records. To our knowledge, no measurement has yet characterised
the quantity that every air-to-water model takes as its input: the
airborne sound that arrives at the sea surface beneath the rotor.

The gap is not specific to the offshore problem; it reflects how
wind-turbine noise is measured and predicted in general. The emission
standard IEC~61400--11 prescribes a single ground-board microphone at a
reference position downwind of the turbine, far enough away for the rotor to
be treated as compact \cite{iec61400}, and the noise level received at a
dwelling is obtained with ISO~9613--2, which represents the turbine as a
\emph{point source} subject to geometric divergence, atmospheric absorption
and ground effect \cite{iso9613} and is known to under-predict the received
level when the atmospheric boundary layer is stably stratified (typically in
the evening and at night), increasingly so with hub height
\cite{vandenberg2006,kalapinski2009}. Microphone arrays are used, but as beamforming arrays placed about one rotor
diameter from the turbine or in wind tunnels, to locate the sources on the
blades rather than to map the level on the ground \cite{nrel2014,ocker2022}.
The near-rotor footprint, that is, the distribution of the sound pressure
level (SPL) over the ground beneath and around the rotor, is therefore still
modelled rather than measured \cite{mdpi2026,nrel2018}. Offshore, this
footprint is the sound that arrives at the sea surface. However, the region
beneath the rotor is where a single position or a compact source
is the least adequate. The accepted explanation of \emph{normal} amplitude
modulation (AM)---the periodic ``swish'' heard once per blade passage---is
that the trailing-edge (TE) noise of the downward-moving blade is radiated
mainly towards the ground and convectively amplified, so that most of the
broadband aerodynamic noise reaching the ground is emitted while a blade
sweeps through the lower half of the rotor disc
\cite{oerlemans2007,oerlemans2009,doolan2012,iea39}. The sound arriving at the
ground under the rotor should therefore be both spatially non-uniform and modulated at
the blade-passing frequency $f_{\mathrm{BPF}}=B\,n/60$ for $B$ blades
rotating at $n$~rpm---below \SI{0.5}{Hz} for the large, slow rotors studied
here---and an air-to-water model fed with a time-averaged level at a single
position misses both features.

The present work addresses this gap with field measurements under operating
utility-scale turbines on land, where the ground beneath the rotor stands in
for the sea surface, and ground-board microphones record the sound arriving
at it. Under a
\SI{2}{MW} direct-drive turbine (rotor diameter \SI{122}{m}, hub height
\SI{145}{m}) the sound field was sampled with a $4\times3$ microphone grid
spanning a \SI{92}{m}$\times$\SI{45}{m} rectangle in and downstream of the
rotor plane, time-stamped against the turbine's supervisory control and data acquisition (SCADA) records so that the records can be referred
to a common operating point; a second campaign under a \SI{7.15}{MW}
turbine (\SI{220}{m} rotor) recorded five ground stations simultaneously on
both sides of the tower. The objectives are (i)~to map the time-averaged
level over the under-rotor footprint, (ii)~to resolve its blade-passing
modulation and the spatial--temporal structure of that modulation,
(iii)~to use the measured footprint as the level arriving at the sea surface in a ray-tracing solver for
air-to-water transmission, giving a measurement-based estimate of the
underwater level beneath operating turbines. The paper thereby links the
onshore question of how turbine noise is distributed under the rotor to the
offshore question of how much of it enters the sea when turbines are located in offshore sites.

We summarise below the contributions of the present work:
(1)~A near-field ground-grid measurement
protocol that captures the SPL footprint under an operating utility-scale
turbine, time-synchronised to SCADA and corrected to a common operating
point, which provides the measured sound level at the surface that air-to-water
transmission models require as input; (2)~evidence that the blade-passing modulation forms a
\emph{travelling} level maximum across the footprint, quantified by
inter-microphone time lags; (3)~spatial maps of $L_{Aeq}$ and of
blade-passing modulation depth, including the counter-intuitive finding that
the broadband footprint grows \emph{downstream} rather than peaking under the
rotor, and the identification of a rotor-locked drivetrain tone that
dominates the excess at the tower foot;
(4)~a first estimate of the resulting underwater field, obtained by feeding
the measured footprint through the air-to-water transmission of rays as
the level arriving at a flat sea surface; (5)~a second synchronous two-sided
campaign under a \SI{7.15}{MW}, \SI{220}{m} rotor at rated speed that tests the
left--right symmetry of the footprint, resolves the blade-passing phase
across the tower and carries the underwater estimate to an offshore-sized
machine.

\section{Field campaigns and methods}\label{sec:experiment}
Two campaigns were carried out with the same measurement chain of
microphones, windscreens and data-acquisition units. The first sampled the footprint of a \SI{2}{MW} turbine with a $4\times3$ grid
inside the rotor radius, recorded line pair by line pair in two \SI{10}{min}
windows at low wind, below rated power. Because its four lines were not
simultaneous and the grid covered one lateral quadrant only, so that the
left--right symmetry of the footprint about the wind axis had to be assumed,
the second campaign was designed around these two points on a much
larger, \SI{7.15}{MW} machine, with five stations recording simultaneously on
both sides of the tower; it also provides a second operating point---rated
rotor speed at about \SI{60}{\percent} of rated power.

\subsection{Turbines and sites}
The first campaign was made beneath a three-bladed, direct-drive turbine of \SI{2}{MW} rated power: rotor diameter $D=\SI{122}{m}$ (radius $R=\SI{61}{m}$), hub height $H=\SI{145}{m}$. The
site is a flat inland location in China. Operating state (rotor speed, pitch,
power, nacelle orientation, yaw error) was taken from the turbine SCADA
system as \SI{10}{min} statistics.
The inflow was independently measured by a co-located vertical-profiling
Doppler wind lidar (LEVIATHAN LaserMast), which reports wind
speed, direction and turbulence intensity (TI) from \SIrange{40}{260}{m} in
\SI{20}{m} range gates with a data refresh interval below \SI{1}{s}. The
quoted wind-speed accuracy is \SI{0.1}{m/s} (uncertainty \SIrange{2}{3}{\percent})
and the wind-direction accuracy \SI{1}{\degree}. The terrain between lidar and
turbine is flat and open, so the measured profiles are representative of the
rotor inflow. The same instrument chain was used by Yan et al.\ \cite{yan2026} to validate their
aeroacoustic source model, whose improved turbulence-inflow-noise
formulation is the natural source input for the present footprint.

The second campaign was made beneath a pitch-regulated,
variable-speed, three-bladed turbine of \SI{7.15}{MW} rated power: rotor diameter
$D=\SI{220}{m}$ ($R=\SI{110}{m}$), hub height $H=\SI{160}{m}$. It stands on
flat agricultural land in China. The rotor turns
clockwise when viewed from upwind (checked on a video recorded at the site),
so that with the southerly wind of the test
the blades descend on the eastern side of the disc. SCADA was available with
\SI{30}{s} resolution and the same lidar stood \SI{700}{m}
upwind of the turbine.

\subsection{Instrumentation and data acquisition}\label{sec:instruments}
Each station used a GRAS 46AZ pre-polarised free-field microphone
(frequency response \SI{0.5}{Hz} to \SI{20}{kHz}, sensitivity \SI{50}{mV/Pa},
dynamic range \SIrange{17}{138}{dB}) fitted with a primary foam windscreen
and a custom secondary windscreen. The microphones were connected to two
four-channel JZ~233 data-acquisition units, so that the six channels of a
line pair were recorded in the same window, sampling at
$f_s=\SI{10}{kHz}$ with \SI{600}{s} per channel. Each
microphone was mounted flush on a \SI{2.5}{mm} metal ground board following
IEC~61400--11 \cite{iec61400}. Records are stored as calibrated pressure
(\si{Pa}); the twelve \SI{600}{s} records therefore contain
$6\times10^{6}$ samples per channel. At the \SI{7.15}{MW} site the same chain was used (ground-board microphones
with windscreens, \SI{10}{kHz} sampling, calibrated pressure), with two
differences: five channels were recorded \emph{continuously} for
\SI{90}{min} in three consecutive \SI{30}{min} files per acquisition
unit, and the channels were distributed over two acquisition units (DAQ~1:
two channels; DAQ~2: three channels). The channels of one unit share a
clock and are sample-synchronous. The two units have separate clocks, so their records were aligned afterwards
by cross-correlating the machinery noise of the nacelle
(\SIrange{200}{700}{Hz}), which all five stations record. The alignment is
accurate to about \SI{10}{ms}, which is \SI{1.4}{\degree} of the
blade-passing period.

The secondary windscreen is a hemispherical aluminium frame of
\SI{45}{cm} diameter carrying a textile layer with \SI{2}{cm} fibres, and
suppresses wind-induced flow noise at the microphone, which is the dominant
contaminant of ground-level turbine measurements at low frequency. Its
insertion loss was measured in an anechoic chamber (loudspeaker
\SIrange{100}{8000}{Hz}, white-noise excitation, source and microphone at
\SI{1.6}{m} height and \SI{1.8}{m} separation; four repeats of \SI{2}{min}
averaged) \cite{yan2026}. In one-third-octave bands it is below \SI{1}{dB} up
to \SI{315}{Hz}, \SIrange{1.3}{1.8}{dB} between \SI{400}{Hz} and \SI{1}{kHz}
and \SIrange{0.9}{2.8}{dB} between \SI{1.25}{kHz} and \SI{5}{kHz}, and is
taken as \SI{0}{dB} below \SI{100}{Hz}; the repeatability standard deviation
across the four repeats is \SIrange{0.1}{0.3}{dB}. The insertion loss is
corrected band by band in every level reported in this paper, in both
campaigns, by applying the measured band values as a spectral gain to the
recorded pressure. The correction raises the free-field footprint $L_{Aeq}$
(\SIrange{50}{2000}{Hz}) by \SIrange{1.0}{1.5}{dB} at the \SI{2}{MW} site and by
\SIrange{1.4}{1.5}{dB} at the \SI{7.15}{MW} site, and the broadband
underwater estimates by \SIrange{0.2}{0.7}{dB}. Because the same windscreen
is fitted to every channel, the correction is nearly common to all stations
and leaves the \emph{relative} spatial structure that is the subject of this
paper essentially unchanged (the \SI{2}{MW} footprint range changes by
\SI{0.3}{dB}).

\paragraph{Measurement uncertainty} Following the budget established for the
same instrument chain \cite{yan2026}, the instrumentation and calibration of
the microphone system meet the $\pm\SI{1}{dB}$ tolerance of IEC~61672
\cite{iec61672} over \SIrange{100}{1000}{Hz}; the
lidar contributes \SI{0.2}{m/s} in wind speed and \SI{1}{\degree} in
direction below \SI{10}{m/s}. With the windscreen
insertion loss corrected as above, the combined uncertainty estimated for this
chain in \cite{yan2026} is within \SI{0.3}{dB} on the band
levels---an order of magnitude smaller than the
\SIrange{5.6}{7.5}{dB} spatial variation and the
$\sim$\SI{4}{dB} modulation depth that the paper reports, so the spatial and
modulation structure is well outside the instrument uncertainty. Two
uncertainties are \emph{not} covered by this budget and are treated as
limitations (Section~\ref{sec:limitations}): no turbine-off background record
was acquired, and residual wind-induced (non-acoustic) pressure at the ground
board below \SI{20}{Hz} is not separately characterised.

\subsection{Microphone layouts}
\begin{figure}[t]
  \centering
  \includegraphics[width=0.9\linewidth]{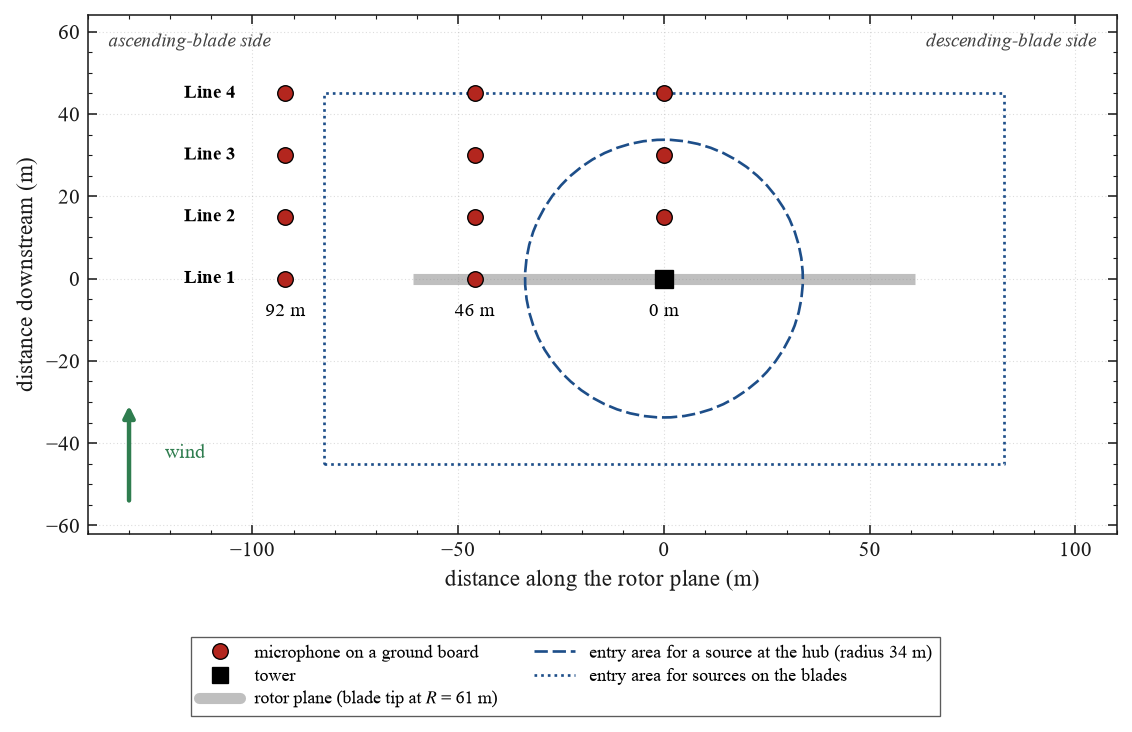}
  \caption{Plan view of the $4\times3$ microphone grid at the \SI{2}{MW} turbine. The wind
  blows toward the top of the figure, and the grid lies on the side where the blades move
  upward. The distance of each point from the tower along its line is given below Line~1.}
  \label{fig:layout}
\end{figure}

At the \SI{2}{MW} site, twelve ground microphones formed a $4\times3$ grid (Fig.~\ref{fig:layout}).
Four \emph{lines} parallel to the rotor plane were placed at
\SIlist{0;15;30;45}{m} downstream (Line~1 in the rotor plane, Line~4
farthest downstream). Each line carried three points at
\SIlist{0;46;92}{m} measured along the array from the tower, which is located at
one corner of the rectangle. We call the \SI{0}{m} point of each line its
tower-side point; on Line~1 this point lies at the foot of the tower and is
called the tower-foot point. The far point (\SI{92}{m}) lies just beyond
the blade-tip radius ($R=\SI{61}{m}$). The rotor turns clockwise when viewed
from upwind, and the grid lies to the left of the wind direction for an
observer looking downwind, that is, on the side of the tower where the blades
move upward; the order in which the level peaks arrive along each line
confirms this (Section~\ref{sec:travelmax}). In Fig.~\ref{fig:layout}, and in the
corresponding figure for the larger turbine below, the dashed circle is the area of
the surface through which sound from a source at the hub could enter the water
(radius $H\tan\theta_c=\SI{34}{m}$ here), and the dotted outline is the larger
area reached from the blades. Each channel was sampled at
$f_s=\SI{10}{kHz}$ for \SI{600}{s} and stored as calibrated pressure
(\si{Pa}). The grid was placed in a field of ripe wheat about \SI{0.8}{m} high. At
each station, the stalks were pressed flat under and around the board, so that
the board lay level on the flattened straw and the standing crop began a short
distance from its edge. The exception is the tower-foot point, whose
board lay on the concrete foundation about \SI{1}{m} from the tower wall; therefore its
level also contains the reflection from the wall and any sound
radiated by the tower itself.
On the ground board the reflected wave arrives in phase with the direct
wave and doubles the pressure; therefore, all levels in this paper are 
reduced by $20\log_{10}2=\SI{6}{dB}$ and reported as free-field levels,
which is also the quantity needed at the sea surface in
Section~\ref{sec:marine}.

\begin{figure}[t]
  \centering
  \includegraphics[width=0.9\linewidth]{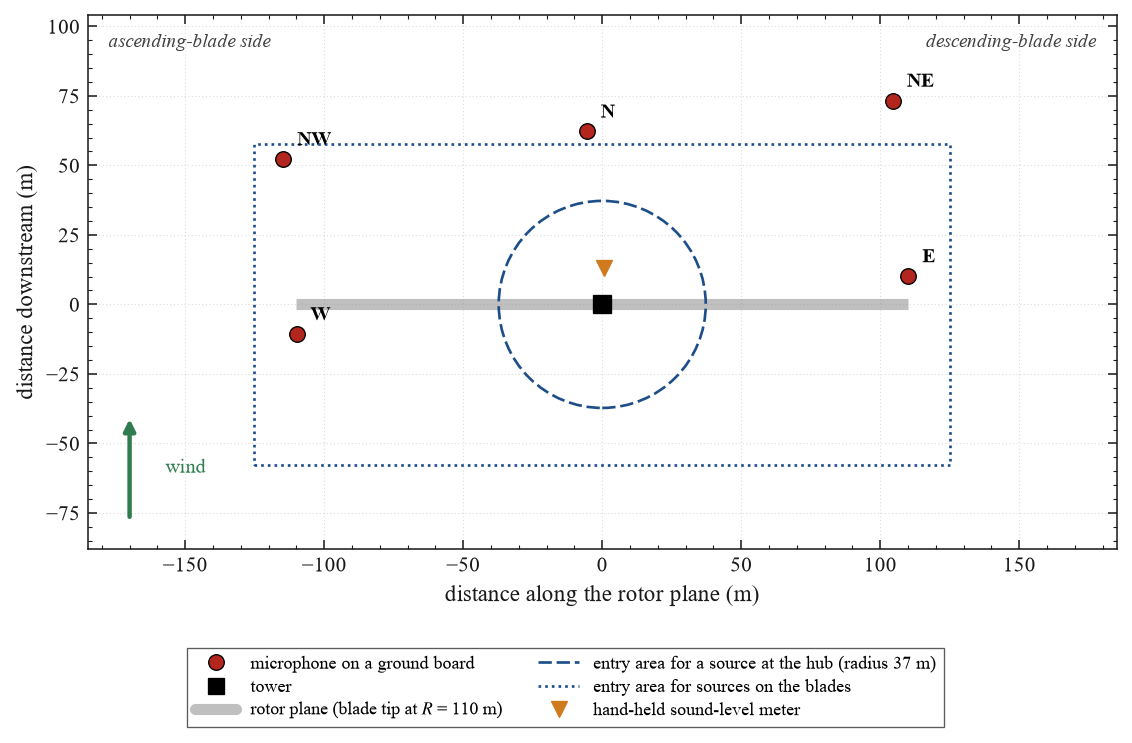}
  \caption{Plan view of the five stations at the \SI{7.15}{MW} turbine, drawn in the same
  way as Fig.~\ref{fig:layout}, for the mean wind direction of the test (from \SI{189}{\degree}).
  The stations are named after their compass direction from the tower.}
  \label{fig:hdlayout}
\end{figure}

For the \SI{7.15}{MW} turbine, five ground-board microphones were used
(Fig.~\ref{fig:hdlayout}); they are called stations E, W, NW, N and NE below. Their
positions were measured with a satellite positioning receiver that was accurate to a few
centimetres. Two lie on either side of the tower at the blade-tip radius (E and W,
\SI{110}{m} east and west of the tower), connected to DAQ~1; three lie on a
parallel line about \SI{60}{m} downstream of the tower (NW, N and NE),
connected to DAQ~2. Both lines run at a bearing of \SI{94}{\degree}, that is,
at right angles to a wind from \SI{184}{\degree}. During the recording the wind
came from \SI{189}{\degree} on average, so the rotor plane was turned by about
\SI{5}{\degree} against the two lines: station E then lay \SI{10}{m} downstream
and station W \SI{11}{m} upstream of the rotor plane, and NE lay \SI{21}{m}
farther downstream than NW (Fig.~\ref{fig:hdlayout},
Table~\ref{tab:hdstations}). For the air-to-water
transmission of Section~\ref{sec:marine}, the downstream line lies at the
downstream edge, and the rotor-plane stations near the lateral edge of the
surface area through which the noise of the rotating blades would enter the
sea (for sources at $0.8R$ this area extends
$(H+0.8R)\tan\theta_c=\SI{58}{m}$ downstream of the rotor plane and
$0.8R+H\tan\theta_c=\SI{125}{m}$ to each side of the tower), so the
layout samples the boundary of that area (dashed circle of radius
$H\tan\theta_c=\SI{37}{m}$ and dotted outline in Fig.~\ref{fig:hdlayout}). The boards were placed in fields of young
maize, about \SI{0.3}{m} high, on otherwise bare soil. A hand-held sound-level
meter was also placed about \SI{14}{m} downstream of the tower; its record is dominated by the equipment on the tower base (its
A-weighted level stayed within \SI{\pm0.6}{dB} of \SI{62}{dBA} for two hours
while the rotor stations fluctuated by several decibels, and its spectrum is
flat up to \SI{3}{kHz}), so it is not used for the rotor footprint.

\begin{figure}[t]
  \centering
  \includegraphics[width=\linewidth]{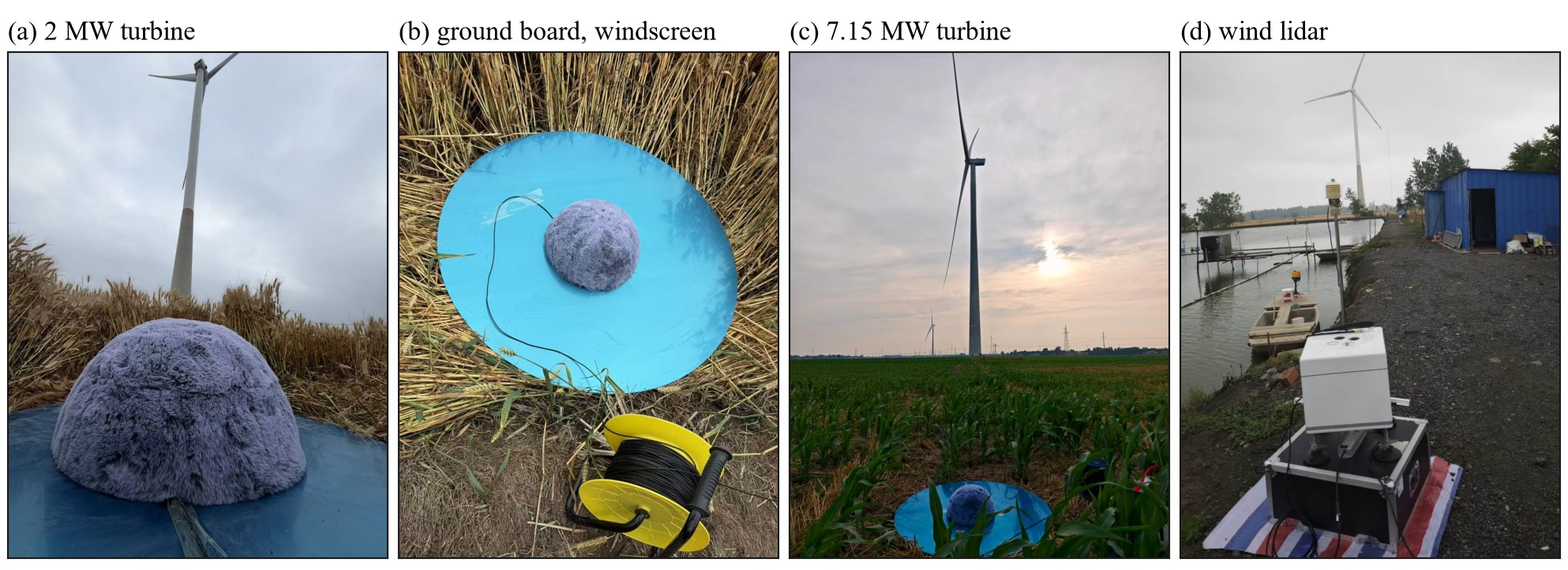}
  \caption{Photographs of the measurements: (a)~the \SI{2}{MW} turbine seen from a
  microphone position in the wheat field; (b)~a ground board with its hemispherical
  windscreen; (c)~the \SI{7.15}{MW} turbine seen from station~E, in the rotor plane;
  (d)~the wind lidar.}
  \label{fig:photos}
\end{figure}

Figure~\ref{fig:photos} shows photographs taken during the two campaigns: the
turbines seen from a microphone position, a ground board with its windscreen on
the flattened wheat, and the lidar.

\subsection{Operating and inflow conditions}
The two line pairs were recorded in separate \SI{10}{min} windows; the
combined SCADA and lidar state is summarised in Table~\ref{tab:scada}. Both
windows correspond to below-rated conditions (Region~2), with the turbine operating at low wind
(hub-height \SIrange{4.3}{5.0}{m/s}) with fine pitch
(\SIrange{0.4}{0.9}{\degree}), i.e.\ the rotor is near peak $C_p$  and the
blades are not feathered. The wind came from the west-north-west
($\sim$\SI{281}{\degree}) with a small yaw error ($\sim$\SI{-7}{\degree}),
and the air was warm and humid (\SI{24}{\degree}C; the humidity sensor read
\SI{100}{\percent} throughout). The blade-passing frequency $f_{\mathrm{BPF}}=3n/60$ is
\SI{0.48}{Hz} for Lines~1--2 and \SI{0.44}{Hz} for Lines~3--4; because rotor
speed drifts within a \SI{600}{s} record, $f_{\mathrm{BPF}}$ wanders by a
few hundredths of a Hertz---a point we return to in
Section~\ref{sec:results}.

\begin{figure}[t]
  \centering
  \includegraphics[width=\linewidth]{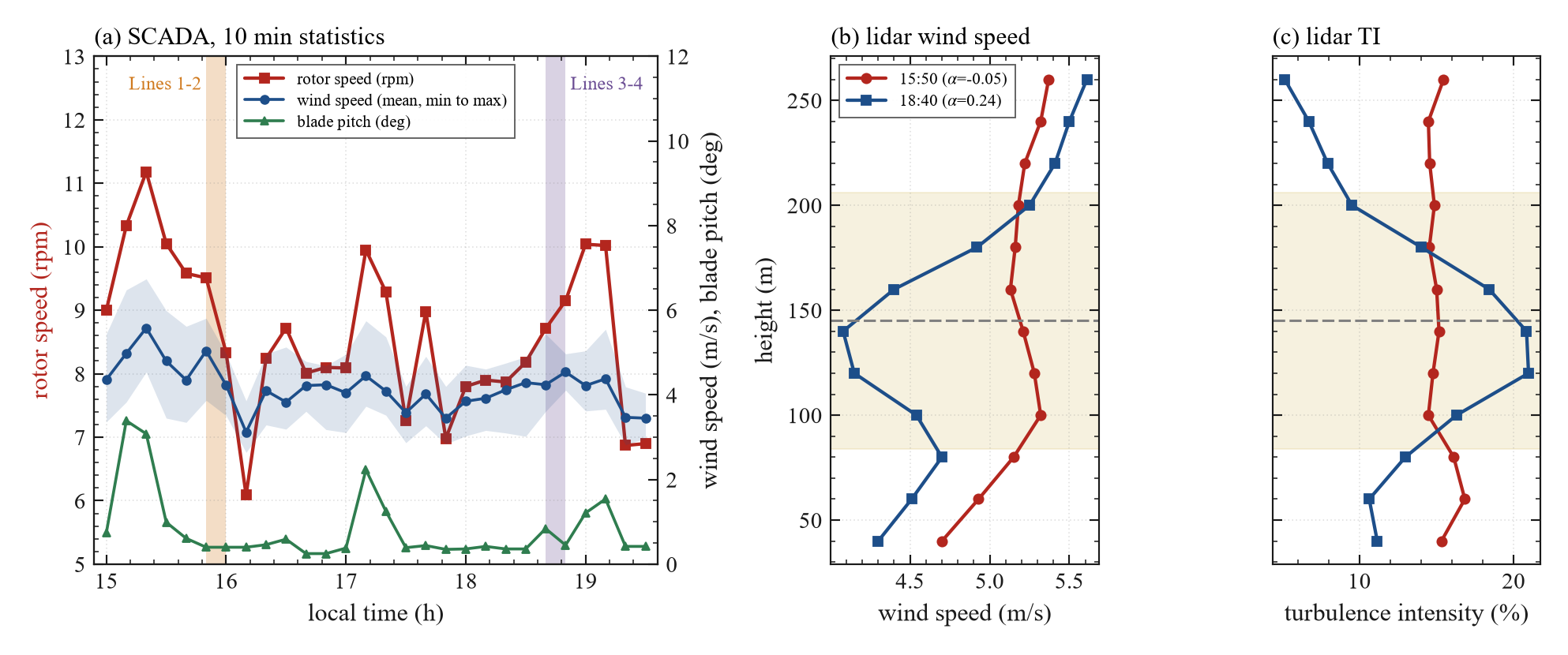}
  \caption{Operating point and inflow at the \SI{2}{MW} site: (a)~SCADA \SI{10}{min}
  statistics of rotor speed, wind speed (mean, with the band from minimum to maximum) and
  blade pitch, with the two measurement windows shaded; (b,~c)~lidar wind-speed and
  turbulence-intensity profiles of the two windows.}
  \label{fig:wind}
\end{figure}

The lidar shows that the two line pairs were recorded under markedly
different \emph{inflow} (Fig.~\ref{fig:wind}b,c). During the 15:50--16:00
window (Lines~1--2), the wind profile across the rotor was nearly uniform
(rotor-span shear exponent $\alpha\approx0$, wind-speed variation
$<\SI{0.1}{m/s}$ across the disc), with a turbulence intensity of about
\SI{15}{\percent}. By the 18:40--18:50 window (Lines~3--4), the evening
atmospheric boundary layer had begun to stabilise. The profile then had a
wind-speed minimum at hub height, strong positive shear over the upper half
of the rotor ($\alpha\approx0.24$, $\Delta U\approx\SI{0.6}{m/s}$ across the
disc), and a turbulence intensity that peaked at about \SI{21}{\percent} at
hub height and fell to about \SI{6}{\percent} aloft. Shear and turbulence
in the inflow change the blade loading and hence the trailing-edge and
turbulence-inflow noise. This difference must therefore be kept in mind
when the two line pairs are compared, and it may explain part of the
difference in their footprint and modulation.

\paragraph{Validity of the lidar turbulence intensity} Profiling lidars are
known to under-report turbulence intensity in \emph{low}-turbulence inflow,
because the finite probe volume filters the small-scale fluctuations. An
earlier study with the same type of lidar
\cite{yan2026} documents the effect and introduces an effective turbulence
intensity, $\mathrm{TI}=0.31\sigma_v+0.065$, for
$\sigma_v<\SI{10}{\percent}$. Both windows analysed here have
$\sigma_v>\SI{10}{\percent}$ (\SI{15.9}{\percent} and \SI{13.6}{\percent},
Table~\ref{tab:scada}), so no correction is needed and the lidar TI reported below is used as
measured.

\begin{table}[t]
\centering
\caption{Operating and inflow conditions during the two measurement windows of the
\SI{2}{MW} campaign (SCADA \SI{10}{min} means and lidar).}
\label{tab:scada}
\small
\begin{tabular}{lcc}
\toprule
Quantity & Lines 1--2 (15:50--16:00) & Lines 3--4 (18:40--18:50)\\
\midrule
Hub-height wind speed $U$ (\si{m/s})  & 5.02 & 4.30 \\
Wind direction (\si{\degree})         & 280.4 & 281.0 \\
Turbulence intensity (\si{\percent})  & 15.9 & 13.6 \\
Rotor-span shear exponent $\alpha$    & $\approx 0$ & 0.24 \\
Air temperature (\si{\degree}C)       & 24.0 & 23.6 \\
Relative humidity, sensor reading (\si{\percent}) & 100 & 100 \\
Active power $P$ (\si{kW})             & 410  & 250 \\
Nacelle orientation (\si{\degree})    & 272.5 & 274.1 \\
Yaw error (\si{\degree})              & $-7.9$ & $-6.9$ \\
Rotor speed $n$ (\si{rpm})            & 9.51 & 8.71 \\
Blade pitch (\si{\degree})            & 0.37 & 0.86 \\
$f_{\mathrm{BPF}}=3n/60$ (\si{Hz})    & 0.48 & 0.44 \\
Tip speed $V_{\mathrm{tip}}$ (\si{m/s})& 60.7 & 55.6 \\
Tip-speed ratio $\lambda$             & 12.1 & 12.9 \\
\bottomrule
\end{tabular}
\end{table}

\paragraph{SCADA context of the measured levels} Table~\ref{tab:scada} is
read directly from the turbine SCADA archive (\SI{10}{min} statistics) and
lets the reader place the acoustic data in operational context. In the
table, $V_{\mathrm{tip}}=\Omega R$ is the tip speed, $\lambda=V_{\mathrm{tip}}/U$
the tip-speed ratio and $\alpha$ the power-law shear exponent over the rotor
span; the turbulence intensity is the SCADA \SI{10}{min} value, and the lidar
profile (Fig.~\ref{fig:wind}c) shows in addition a peak of about
\SI{21}{\percent} at hub height in the 18:40 window. Both windows
sit in Region~2 (below-rated): the corrected mean wind speed is
\SIrange{4.3}{5.0}{m/s}, the variable-speed rotor turns at
\SIrange{8.7}{9.5}{rpm} (tip speed \SIrange{55}{60}{m/s},
$\lambda\approx12$--$13$), the blades are at fine pitch
($\le\SI{0.9}{\degree}$, i.e.\ not feathered, near peak $C_p$), and the
nacelle is oriented to $\approx\SI{273}{\degree}$---into the
west-north-westerly wind---so the microphone rectangle lies downwind of the
rotor. The active power (\SIrange{250}{410}{kW}) is a
small fraction of the rating, consistent with the modest, near-field
A-weighted levels reported here (\SIrange{39.0}{44.6}{dBA} free-field across
the footprint). The correspondence is direct: within
each window the \emph{source} emission is fixed by the operating point
(principally the tip speed, $L_{W}\!\propto\!50\log_{10}V_{\mathrm{tip}}$
for trailing-edge noise), while \emph{position} sets the propagation, so the
A-weighted level at each microphone is the sum of an operating-point term
and a spatial term. Because the two windows differ in tip speed by only
\SI{1.9}{dB} (Section~\ref{sec:results}), the operating-point term is small
and the dominant variation across the footprint is spatial---which is what
makes the SCADA-normalised map (Fig.~\ref{fig:leqscada}) a meaningful
single-condition footprint. A-weighting (IEC~61672) is applied throughout
the in-air analysis because it is the basis of wind-turbine noise
assessment (IEC~61400--11) and reflects human-perceived loudness; note that
the raw mean-square pressure is dominated by sub-\SI{20}{Hz} wind and
infrasound, which A-weighting and the band limit deliberately suppress.

\begin{figure}[t]
  \centering
  \includegraphics[width=\linewidth]{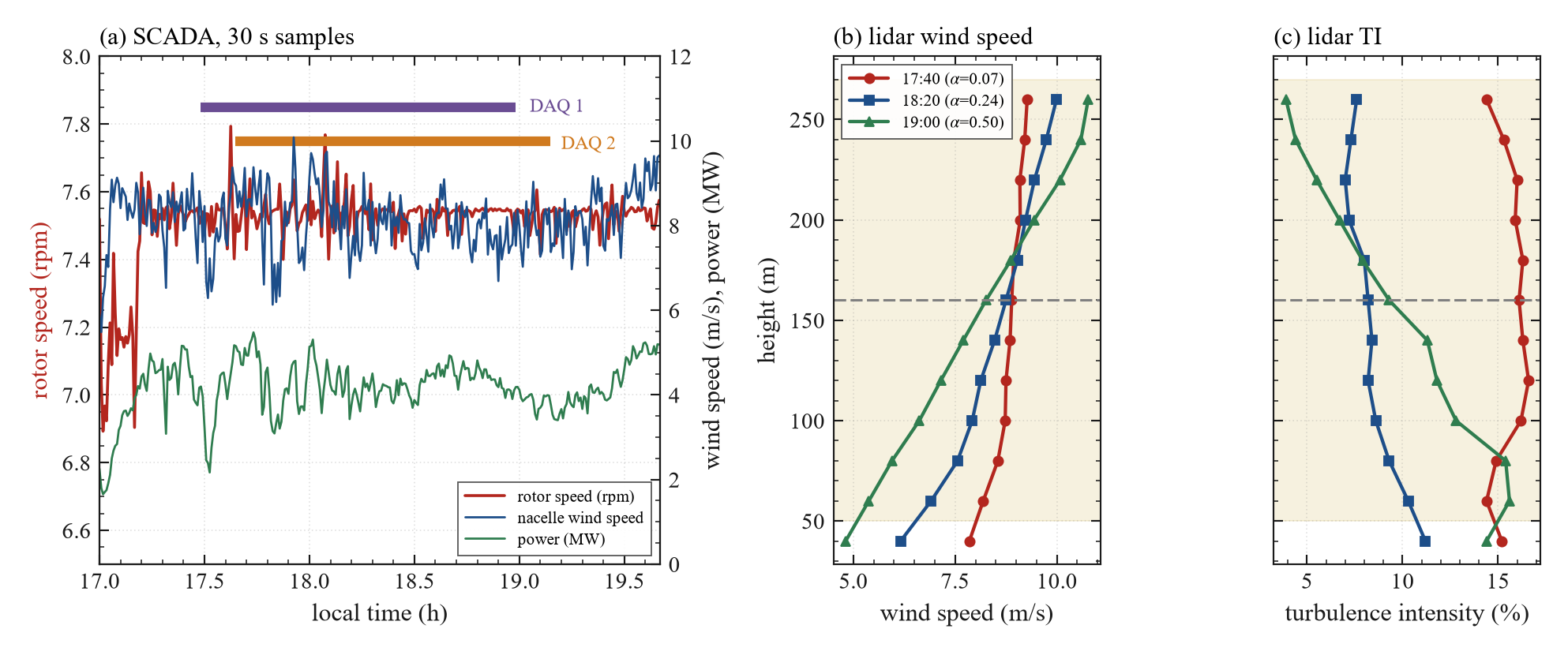}
  \caption{Operating point and inflow at the \SI{7.15}{MW} site: (a)~SCADA rotor speed,
  nacelle wind speed and power; (b,~c)~lidar wind-speed and turbulence-intensity profiles.}
  \label{fig:hdinflow}
\end{figure}

At the \SI{7.15}{MW} site the operating point was steady (Fig.~\ref{fig:hdinflow},
Table~\ref{tab:hdcond}). The bars in Fig.~\ref{fig:hdinflow}a mark the recording
spans of the two acquisition units; panels (b) and (c) show three \SI{10}{min}
intervals, with the rotor span (\SIrange{50}{270}{m}) shaded.
Over the \SI{100}{min} of common recording (17:30--19:10) the rotor turned at
\SI{7.54}{rpm} with a standard deviation of \SI{0.05}{rpm}---the machine
was at its rated rotor speed---at a nacelle wind speed of \SI{8.1}{m/s},
fine pitch (\SI{1.1}{\degree}) and \SI{4.2}{MW} (\SI{59}{\percent} of rated
power). The lidar gives \SI{8.9}{m/s} at hub height (\SIrange{8.3}{9.4}{m/s}
over the \SI{10}{min} intervals), wind from \SI{189}{\degree} (\SIrange{184}{194}{\degree}),
and a hub-height turbulence intensity of \SI{10}{\percent}
(\SIrange{6}{16}{\percent}); the nacelle followed the wind to within a few
degrees. As at the \SI{2}{MW} site, the evening atmospheric boundary layer became stably
stratified during the test: the rotor-span shear exponent rose from $\alpha\approx0.07$ at 17:40
to $0.50$ by 19:00, with the turbulence intensity aloft falling from
\SI{16}{\percent} to \SI{4}{\percent}. Because the rotor speed was fixed by
the controller, the blade-passing frequency was constant,
$f_{\mathrm{BPF}}=3n/60=\SI{0.377}{Hz}$ (period \SI{2.65}{s}), and the tip
speed was \SI{86.9}{m/s} throughout---\SI{26}{m/s} (about \SI{8}{dB} on the
$V_{\mathrm{tip}}^5$ law) above the two windows of the \SI{2}{MW} campaign.

\begin{table}[t]
\centering
\caption{Operating and inflow conditions at the \SI{7.15}{MW} site, 17:30--19:10 (SCADA
\SI{30}{s} data averaged; lidar \SI{10}{min} values, range in brackets).}
\label{tab:hdcond}
\small
\begin{tabular}{lc}
\toprule
Quantity & Value\\
\midrule
Rotor speed $n$ (\si{rpm}) & 7.54 (s.d.\ 0.05)\\
$f_{\mathrm{BPF}}=3n/60$ (\si{Hz}) & 0.377\\
Tip speed $V_{\mathrm{tip}}$ (\si{m/s}) & 86.9\\
Nacelle wind speed (\si{m/s}) & 8.1\\
Lidar hub-height wind speed (\si{m/s}) & 8.9 (8.3--9.4)\\
Lidar wind direction at hub height (\si{\degree}) & 189 (184--194)\\
Lidar hub-height turbulence intensity (\si{\percent}) & 10 (6--16)\\
Rotor-span shear exponent $\alpha$ & 0.07 $\to$ 0.50\\
Blade pitch (\si{\degree}) & 1.1\\
Active power $P$ (\si{MW}) & 4.2 (\SI{59}{\percent} of rated)\\
Tip-speed ratio $\lambda$ & 9.8\\
\bottomrule
\end{tabular}
\end{table}

\subsection{Level time series, removal of non-turbine sound and modulation analysis}\label{sec:despike}
\begin{figure}[t]
  \centering
  \includegraphics[width=0.98\linewidth]{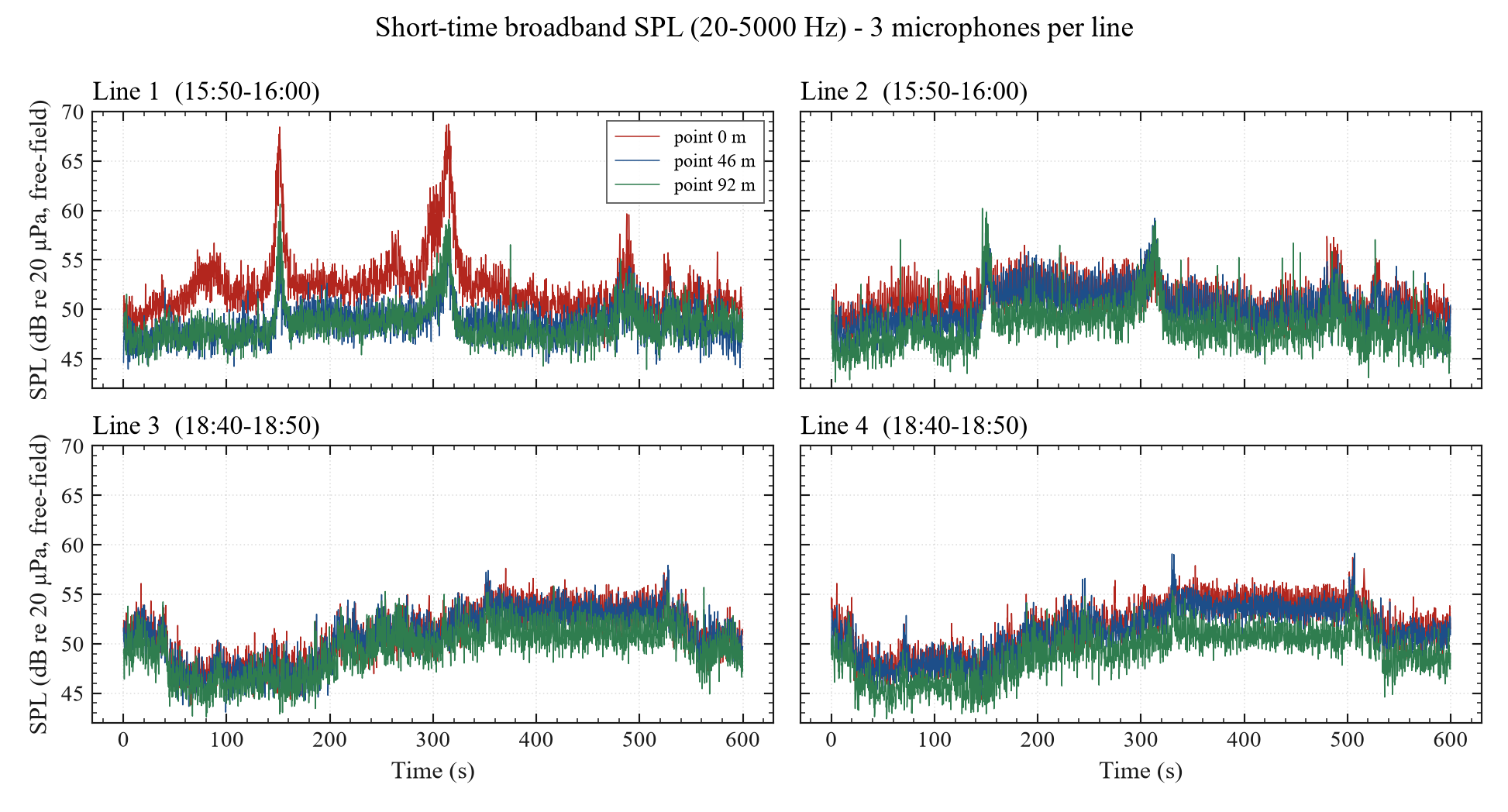}
  \caption{Short-time broadband level (\SIrange{20}{5000}{Hz}, \SI{0.25}{s}
  frames, free field) of the three microphones of each line, before non-turbine sound is removed.}
  \label{fig:splts}
\end{figure}

Figure~\ref{fig:splts} shows the running broadband level
(\SIrange{20}{5000}{Hz}, free-field) of all twelve channels, grouped by line,
which lets the acoustic record be read against the SCADA operating point of
each window (Table~\ref{tab:scada}). Three features stand out. First, within
every line the far point (\SI{92}{m}, green) is the quietest; on Line~1 the
tower-foot point (\SI{0}{m}, red) is \SIrange{3}{5}{dB} louder than the
other two, whereas on Lines~2--4 the \SI{0}{m} and \SI{46}{m} points are
close. Second, the \emph{time evolution} tracks the operating point:
in the 15:50 window (Lines~1--2) the level is nearly steady about its
mean (\SI{5.0}{m/s}, \SI{9.5}{rpm})---a local maximum of wind and power in
the surrounding hours (Fig.~\ref{fig:wind}a)---whereas in the 18:40 window
(Lines~3--4) it dips during the second and third minutes, then rises by
\SIrange{6}{8}{dB} to a plateau over minutes 6--9 and drops again in the
last minute. The SCADA record (Fig.~\ref{fig:wind}a) explains the rise:
the rotor is \emph{speeding up}, its speed climbing from \SI{8.2}{rpm} at
18:30 to \SI{9.2}{rpm} at 18:50 and \SI{10.0}{rpm} by 19:00 at nearly
constant wind (\SIrange{4.2}{4.5}{m/s}) and fine pitch, so the \SI{10}{min}
window straddles a rising tip speed and the broadband level rises with it,
consistent with the $V_{\mathrm{tip}}$-dependence of trailing-edge noise.
Third, two pronounced excursions at $t\approx150$ and \SI{315}{s} appear
\emph{only} in the 15:50 window (strongest on Line~1, \SI{0}{m}); we analyse
them below, together with a check of every record for sound that does
not come from the turbine.

\begin{figure}[t]
  \centering
  \includegraphics[width=0.98\linewidth]{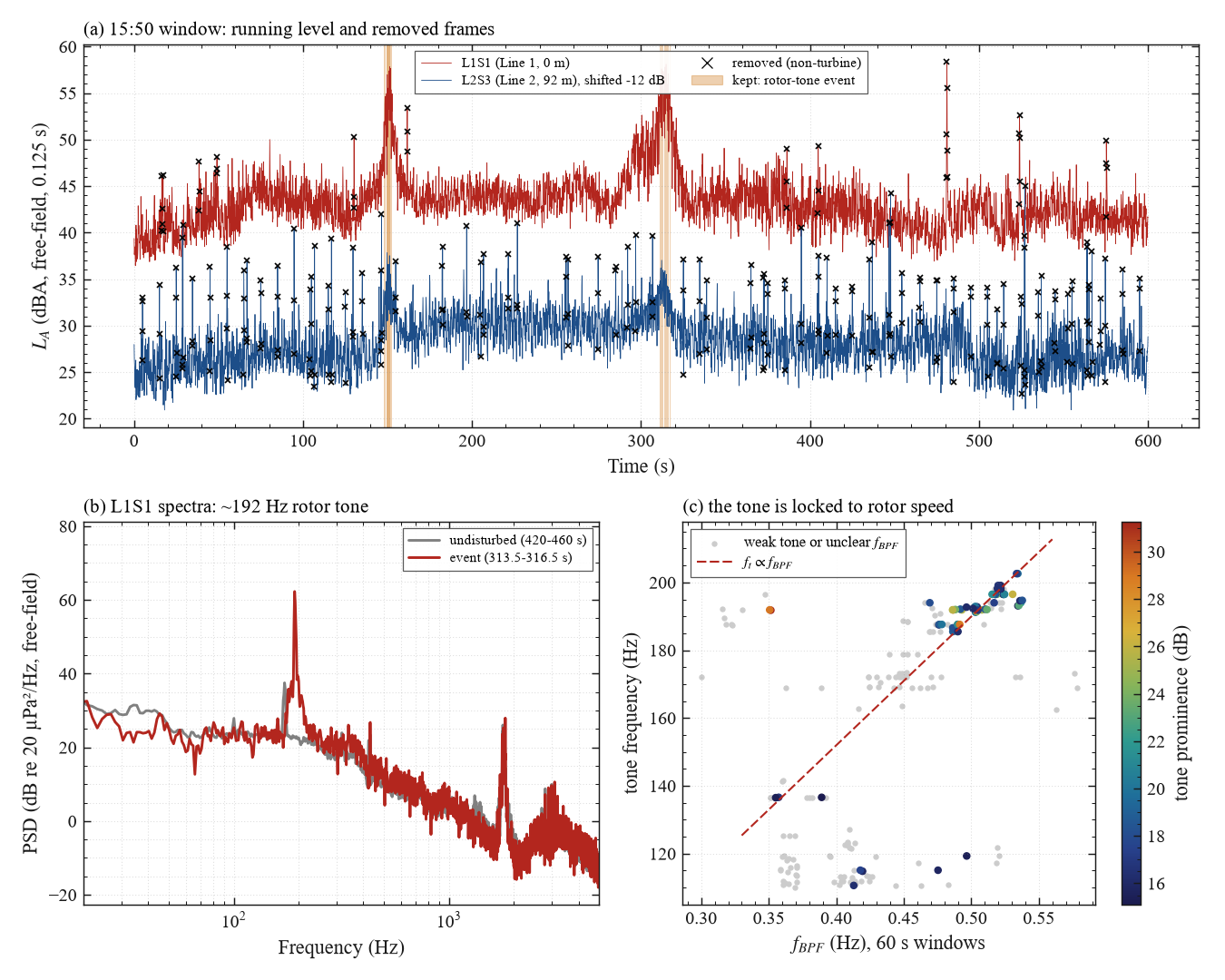}
  \caption{Removal of non-turbine sound in the 15:50 window. (a)~Running
  A-weighted level at two points, with the removed frames ($\times$) and the two rotor-tone
  events that are kept (shaded). (b)~Spectra at Line~1, \SI{0}{m}, during an event and in an
  undisturbed interval. (c)~Tone frequency against blade-passing frequency in \SI{60}{s} windows.}
  \label{fig:transients}
\end{figure}

The short-time level of every channel shows a nearly steady background,
modulated by the rotor, with medians of \SIrange{48}{52}{dB}
(\SIrange{20}{5000}{Hz}) and \SIrange{38}{43}{dBA}
(\SIrange{50}{2000}{Hz}) in the 15:50 window. Two kinds of excursion are
superimposed on it. The first kind are two long events, at
$t\approx\SI{150}{s}$ and $t\approx\SI{315}{s}$, which reach about
\SI{69}{dB} broadband at the tower-foot point (Line~1, \SI{0}{m}),
\SIrange{15}{20}{dB} above the local baseline, and are visible at all six
microphones of the window (Fig.~\ref{fig:transients}a, where the curve of
Line~2, \SI{92}{m}, is shifted by $-\SI{12}{dB}$ for clarity). Their excess
is carried by a sharp tone near \SI{192}{Hz}
(Fig.~\ref{fig:transients}b). The second kind are short excursions that do
not come from the turbine: an impulsive artefact that recurs strictly every
\SI{10.0}{s} at the \SI{92}{m} point of Line~2 (and, more weakly, at its
\SI{46}{m} point), whose strict periodicity points to an instrumental
origin, and a few isolated broadband transients without tonal content (for
example at 128, 480 and \SI{523}{s}).

The tone that carries the two events is not confined to them: it is present
at every microphone in both windows, and its frequency $f_t$ drifts slowly
with the rotor speed. In the 66 one-minute windows (all channels) in which
both the tone and the blade-passing line are well defined, $f_t$ is a fixed
multiple of the blade-passing frequency, $f_t\approx400\,f_\mathrm{BPF}$,
with a ratio that varies by about \SI{1}{\percent} between windows
(Fig.~\ref{fig:transients}c). It ranges from about \SI{137}{Hz} early in
the 18:40 window, while the rotor speeds up, to about \SI{199}{Hz} once the
rotor has reached its higher speed. It is therefore a rotor-locked
generator tone of the direct-drive machine. The two events occur when its
drifting frequency crosses about \SI{192}{Hz}, once rising (\SI{151}{s})
and once falling (\SI{314}{s}). This is consistent with the tone sweeping
through a structural resonance, which would also explain why the events are
strongest at the tower foot. The events are therefore turbine noise and are
retained.
A second, weaker tonal component is present at all twelve stations in both
windows: a group of lines between \SI{1.77}{kHz} and \SI{1.83}{kHz}. Its
frequency stays in this range while the rotor-locked tone moves from
\SI{162}{Hz} to \SI{206}{Hz} within the 15:50 window, so it is not tied to
the rotor speed. Its origin was not identified, but a fixed frequency
points to the electrical equipment of the turbine. Its own level is
\SIrange{27}{39}{dBA} (free field), and it is retained as well.

Only the second kind is removed, by a two-step rule. First, a
\SI{0.125}{s} frame of the A-weighted \SIrange{50}{2000}{Hz} level is a
candidate if it exceeds the \SI{30}{s} running median by more than
\SI{6}{dB}, and consecutive candidates are grouped into events. Second, the
excess of each event is recomputed with the rotor tone and its second
harmonic notched out ($\pm\SI{12}{Hz}$ and $\pm\SI{24}{Hz}$ around the tone
frequency, tracked every \SI{10}{s}). If the excess then falls to
\SI{6}{dB} or less, the event is carried by the turbine tone and is kept;
otherwise it is removed, with one guard frame on each side, from the
channel on which it occurs. The rule removes \SI{5.3}{\percent} of the
record at the \SI{92}{m} point of Line~2, \SI{1.5}{\percent} at its
\SI{46}{m} point and at most \SI{0.8}{\percent} elsewhere (at most
\SI{0.5}{\percent} in the 18:40 window). It lowers the footprint $L_{Aeq}$
by \SI{0.5}{dB} at the \SI{92}{m} point of Line~2 and by at most
\SI{0.08}{dB} at every other station.

The records with the non-turbine sound removed are used both for the in-air
footprint and, unweighted, as the spectrum at the sea surface in the
underwater assessment (Section~\ref{sec:marine}). The tonal events are kept
in both, because they are radiated by the turbine; they also fall in the
\SIrange{125}{250}{Hz} range to which low-frequency cetaceans are
sensitive. For the in-air footprint, it is nevertheless informative to
separate the tone from the broadband aerodynamic noise. Notching the tone
out of the records lowers $L_{Aeq}$ by \SI{2.6}{dB} at the tower-foot point
of Line~1 and by \SIrange{0.35}{1.15}{dB} at the other stations
(Section~\ref{sec:results}). The level obtained in this way still contains
the weaker tonal component near \SI{1.8}{kHz}; removing it as well would
lower the level by a further \SI{2.8}{dB} at the tower-foot point of
Line~1 and at the \SI{92}{m} point of Line~2, and by
\SIrange{0.1}{1.1}{dB} at the other stations.

All processing uses a Hann-windowed short-time analysis. For a window $x_m$ of length $N_w$ the DC offset is removed and
the one-sided power spectral density estimated as
\begin{equation}
\hat{S}(f_k)=\frac{2\,|\mathrm{FFT}(w\,x_m)|^2}{f_s\sum_n w_n^2},
\end{equation}
with $w$ the Hann window. The (optionally A-weighted, band-limited)
sound-pressure level of the window is
\begin{equation}\label{eq:Lt}
L(t_m)=10\log_{10}\!\Big(\frac{1}{p_{\mathrm{ref}}^2}
\sum_{f_k\in[f_1,f_2]} W_A(f_k)\,\hat{S}(f_k)\,\Delta f\Big),
\quad p_{\mathrm{ref}}=\SI{20}{\micro\pascal},
\end{equation}
where $W_A$ is the IEC~61672 A-weighting applied as a power multiplier.
This frequency-domain integral equals the time-domain mean-square level by
Parseval's theorem when $W_A\equiv1$ and $[f_1,f_2]$ is the full band; the
spectral form is retained so that weighting and band limits can be applied
consistently. Unless stated otherwise the running level uses a
\SI{0.1}{s} window stepped by \SI{0.05}{s} (level rate \SI{20}{Hz}) over
the band \SIrange{50}{2000}{Hz}, which emphasises the mid-frequency content
that carries the blade-passing modulation while excluding the dominant sub-\SI{20}{Hz}
wind/infrasound energy.

\paragraph{Frequency weighting: in-air versus underwater} A-weighting
represents the sensitivity of the \emph{human} ear and is the correct choice
for the in-air map of received levels and for comparison with wind-turbine noise
standards. It is, however, inappropriate for assessing exposure of
\emph{marine} fauna, whose audiograms differ completely from the
A-weighting curve and from each other. The physically meaningful quantity
that crosses the air--sea interface is the unweighted (linear, ``Z'')
sound pressure, and marine-exposure criteria are expressed either as
unweighted band levels compared with species audiograms or with
group-specific auditory weighting functions (US National Marine Fisheries Service, NMFS~\cite{nmfs2018}; Southall
et al.\ \cite{southall2019}) and, for fishes, particle-motion criteria
\cite{popper2014}---never A-weighting. We therefore keep two parallel
representations of the same records: (i)~the A-weighted band levels
$L_A(f_k)$ used for the in-air footprint, and (ii)~the unweighted band
levels recovered by removing the weighting, $L(f_k)=L_A(f_k)-A_{\mathrm{dB}}(f_k)$
(with $A_{\mathrm{dB}}=10\log_{10}W_A$ the A-weighting in decibels),
which are the input to the air-to-water transmission of
Section~\ref{sec:marine}. The underwater spectra are reported unweighted
(re~\SI{1}{\micro\pascal}) and are compared with the hearing thresholds of
marine animals (Section~\ref{sec:uwhearing}).

\paragraph{Modulation analysis} Each time a blade passes, the level at a
microphone rises and falls once, so the level $L(t)$ fluctuates at the
blade-passing frequency $f_{\mathrm{BPF}}=Bn/60$, which for the
three-bladed rotors studied here is three times the rotor frequency. All
modulation results are derived from this slowly varying level, not from the
pressure signal itself, through four quantities.
(i)~The \emph{modulation spectrum} is the Fourier spectrum of $L(t)$ with
its mean removed; a peak at $f_{\mathrm{BPF}}$ shows that the fluctuation
is caused by the blades.
(ii)~The \emph{blade-passing fluctuation} is $L(t)$ band-pass filtered
around $f_{\mathrm{BPF}}$: between \SI{0.25}{Hz} and \SI{0.9}{Hz} at the
\SI{2}{MW} turbine ($f_{\mathrm{BPF}}=\SIrange{0.44}{0.48}{Hz}$) and
between \SI{0.12}{Hz} and \SI{0.9}{Hz} at the \SI{7.15}{MW} turbine
($f_{\mathrm{BPF}}=\SI{0.377}{Hz}$). The filter removes both the slower
changes caused by gusts and the faster random fluctuations.
(iii)~The \emph{time lag} between two microphones is the time shift that
maximises the cross-correlation of their blade-passing fluctuations,
searched within half a blade-passing period; it shows at which microphone
the level maximum arrives first.
(iv)~The \emph{modulation depth} $\Delta L_{\mathrm{BPF}}$ is the
difference, in decibels, between the highest and the lowest level within
one blade passage; its exact definition is given with the results
(Eq.~\eqref{eq:amdepth}).
Time averages are reported as the equivalent continuous level
$L_{Aeq}=10\log_{10}\langle 10^{L_A/10}\rangle$, the level of the
time-averaged mean-square A-weighted pressure.

\section{Results}\label{sec:results}
\subsection{Under-rotor grid of the 2 MW turbine}\label{sec:gyres}
\subsubsection{Spatial distribution of the mean level}
\begin{figure}[t]
  \centering
  \includegraphics[width=0.95\linewidth]{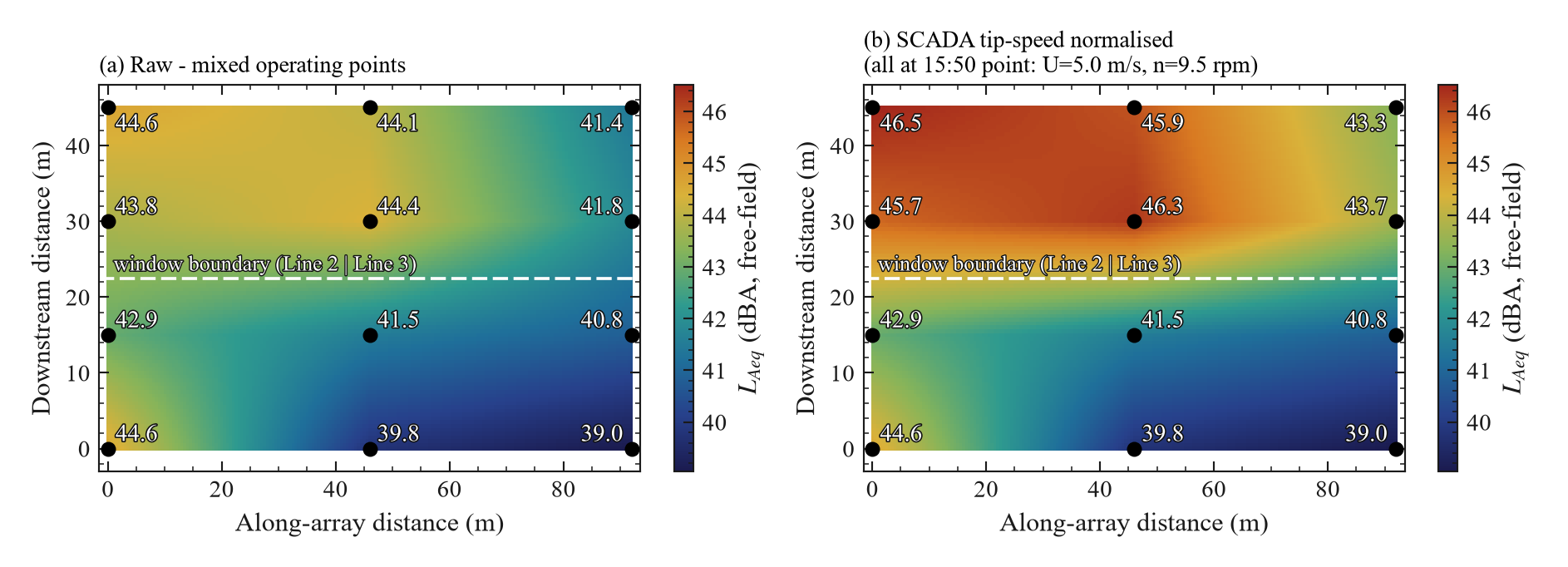}
  \caption{Time-averaged $L_{Aeq}$ across the \SI{2}{MW} grid
  (\SIrange{50}{2000}{Hz}, free field): (a)~as measured and (b)~after the SCADA tip-speed
  normalisation. Markers are the microphones; Line~1 is at the bottom.}
  \label{fig:leqscada}
\end{figure}

The time-averaged A-weighted level (Fig.~\ref{fig:leqscada}a; free field,
\SIrange{50}{2000}{Hz}, non-turbine sound removed) ranges from
\SI{39.0}{dBA} to \SI{44.6}{dBA} across the
\SI{92}{m}$\times$\SI{45}{m} footprint. This \SI{5.6}{dB} spatial
variation cannot be captured by a single reference microphone; the energy
average over the grid is \SI{42.8}{dBA}.

The level varies across the grid in two ways. First, the far point of each
line (\SI{92}{m}, beyond the blade tip) is the quietest on that line,
\SIrange{2.0}{5.6}{dB} below the tower-side point. On Lines~1, 2 and~4 the
level falls monotonically along the line, whereas on Line~3 the \SI{46}{m}
point exceeds the \SI{0}{m} point by \SI{0.6}{dB}. Second, the level
\emph{grows downstream}: from Line~1 (in the rotor plane) to Line~4
(\SI{45}{m} downstream) it rises by \SI{4.3}{dB} at the \SI{46}{m} points
and by \SI{2.4}{dB} at the \SI{92}{m} points. At the tower-side points the
total level is the same on Line~1 and Line~4 (\SI{44.6}{dBA}), because the
tower-foot point of Line~1 carries by far the largest share of the
rotor-locked drivetrain tone (\SI{2.6}{dB};
Section~\ref{sec:despike}).

With the tone notched out, the broadband aerodynamic part of the footprint
(\SIrange{37.9}{44.2}{dBA}, still including the weaker component near
\SI{1.8}{kHz}) grows downstream in every column. At the tower side it rises
monotonically, from \SI{42.1}{dBA} on Line~1 to \SI{44.2}{dBA} on Line~4,
and at the \SI{46}{m} and \SI{92}{m} points it rises by \SI{4.6}{dB} and
\SI{3.2}{dB}. Its maximum is at the downstream tower-side corner (Line~4,
\SI{0}{m}) and its minimum at the far point in the rotor plane (Line~1,
\SI{92}{m}). This downstream growth follows from the directivity of trailing-edge noise.
The trailing edge radiates as a dipole oriented normal to the blade surface,
so its sound is weakest in the plane of the blade and strongest on either
side of it. On the outer part of the blade, where most of the noise is
produced, the chord lies close to the rotor plane, so an observer in that
plane receives little trailing-edge noise, and the level increases as the
observer moves out of the plane. Under the rotor, the angle out of the
rotor plane grows with downstream distance, and so does the received level.
Downward refraction of sound in the downwind direction reinforces this
effect; it is also why standard practice treats the downwind position as
the worst case \cite{vandenberg2006,iec61400}. 
Indeed, the results show
that the maximum is not directly under the rotor, as one might assume, but
downstream of it, which a single downwind reference point cannot reveal. In summary, although the rotor plane is the quietest part of the footprint, the level
there is not negligible: at the tower-foot point the broadband
level is only \SI{2.1}{dB} below the maximum, and it is this region, close
beneath the rotor, through which the sound would enter the sea.

\paragraph{SCADA normalisation of the two windows} Because Lines~1--2 and
Lines~3--4 were recorded in separate \SI{10}{min} windows
(Table~\ref{tab:scada}), part of the apparent step across the
Line~2/Line~3 boundary in Fig.~\ref{fig:leqscada}a reflects a change of
\emph{operating point} rather than position, so the raw interpolation
mixes two source conditions. The two windows differ mainly in tip speed
($V_{\mathrm{tip}}=\SI{60.7}{m/s}$ at 15:50 vs.\ \SI{55.6}{m/s} at 18:40,
from the SCADA rotor speed, Table~\ref{tab:scada}). Since the footprint is dominated by
trailing-edge broadband noise, whose intensity scales as $V_{\mathrm{tip}}^5$,
the source-level difference between the windows is
$\Delta L = 50\log_{10}(V_{\mathrm{tip,A}}/V_{\mathrm{tip,B}})
=\SI{1.9}{dB}$. We therefore add \SI{1.9}{dB} to the Lines~3--4
levels to refer the whole grid to the 15:50 operating point
(\SI{5.0}{m/s}, \SI{9.5}{rpm}) before interpolating
(Fig.~\ref{fig:leqscada}; the dashed line marks the boundary between the two
windows). Note that the correction \emph{raises} the
downstream lines: although Lines~3--4 were measured at the \emph{quieter}
operating point, they already carry the highest broadband levels, so
normalising to a common condition \emph{strengthens} the downstream increase
rather than explaining it away. The normalised footprint spans
\SIrange{39.0}{46.5}{dBA} (\SI{7.5}{dB}, up from \SI{5.6}{dB}), with
the maximum at the downstream tower-side corner (Line~4, \SI{0}{m},
\SI{46.5}{dBA}) and the minimum at the rotor-plane far point (Line~1,
\SI{92}{m}, \SI{39.0}{dBA}); from Line~1 to Line~4 it now grows by
\SI{1.9}{dB} at the tower side (\SI{4.0}{dB} for the broadband part) and by
\SI{6.2}{dB} and \SI{4.3}{dB} at the \SI{46}{m} and \SI{92}{m} points. This
confirms that the downstream growth is a genuine spatial feature and not an
artefact of the changing operating point or of the tonal events.

\begin{figure}[t]
  \centering
  \includegraphics[width=0.95\linewidth]{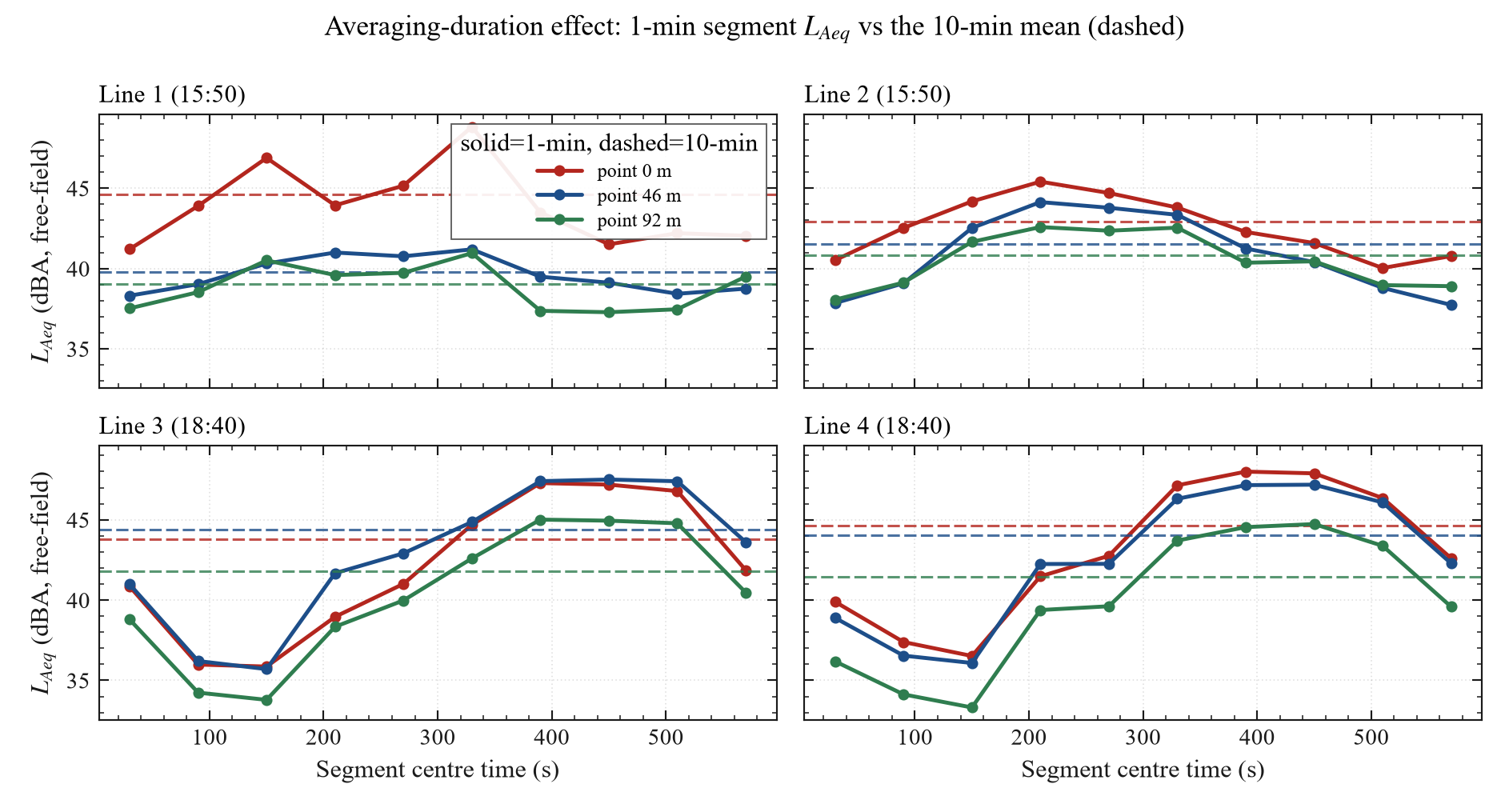}
  \caption{$L_{Aeq}$ of \SI{1}{min} segments (solid) and the \SI{10}{min}
  mean (dashed) at the three points of each line of the \SI{2}{MW} grid.}
  \label{fig:avgdur}
\end{figure}

\paragraph{Sensitivity to averaging duration} Because the $L_{Aeq}$ map is
an energy average, it depends on how long and when the average is taken
(Fig.~\ref{fig:avgdur}). In the steady 15:50 window the \SI{1}{min}
segment levels deviate from the \SI{10}{min} mean by up to
\SIrange{1.5}{3.8}{dB} (\SI{4.2}{dB} at the tower-foot point, where
the two rotor-tone events fall) without a trend; in the 18:40 window, while
the rotor speeds up, they climb by \SIrange{5.9}{6.7}{dB} across the record, so
that the downstream growth is most pronounced in its last minutes. The
standard \SI{10}{min} $L_{Aeq}$ is the representative metric and is what we
report; the SCADA tip-speed normalisation (Fig.~\ref{fig:leqscada}) corrects
the mean cross-window offset, but the within-window non-stationarity of the
18:40 record is a residual that only simultaneous acquisition of all channels
would remove, and a near-field footprint must always be read together with
the SCADA time history.

\subsubsection{Blade-passing modulation}
\begin{figure}[t]
  \centering
  \includegraphics[width=0.85\linewidth]{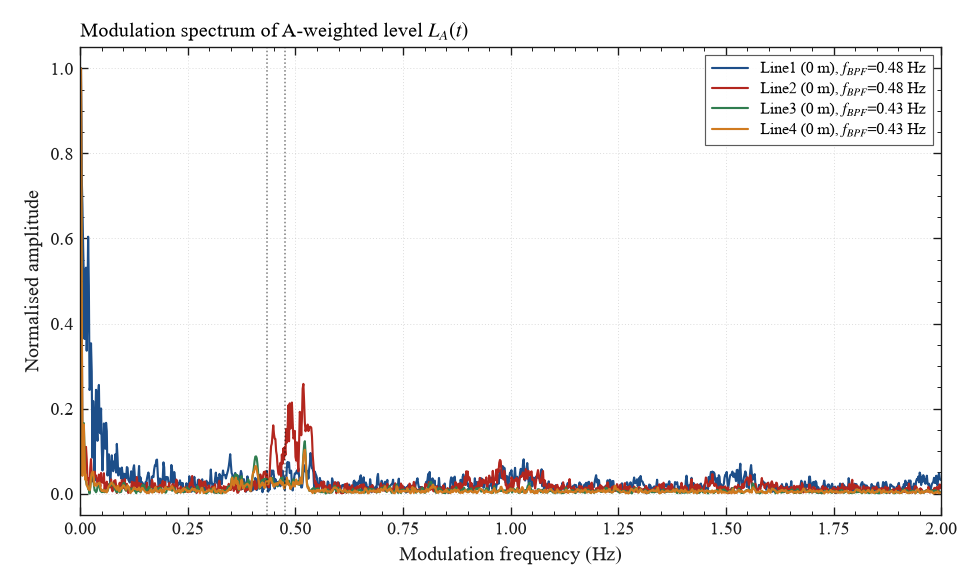}
  \caption{Modulation spectrum of the level $L_A(t)$ at the tower-side point of each
  line. Dotted lines mark the blade-passing frequencies from SCADA.}
  \label{fig:modspec}
\end{figure}

The modulation spectrum of $L_A(t)$ (Fig.~\ref{fig:modspec}) shows a clear
peak in the \SIrange{0.43}{0.55}{Hz} band for all four lines, with weaker
harmonics near \SI{1.0}{Hz} and \SI{1.5}{Hz}. The peak coincides with the
SCADA-derived $f_{\mathrm{BPF}}$ (dotted lines) and is broadened on the
high side, consistent with the rotor accelerating/decelerating within the
record so that the instantaneous $f_{\mathrm{BPF}}$ sweeps. This is direct
evidence that the level fluctuation is locked to blade passage rather than
to turbulence.

\subsubsection{A travelling level maximum}\label{sec:travelmax}
\begin{figure}[t]
  \centering
  \includegraphics[width=0.85\linewidth]{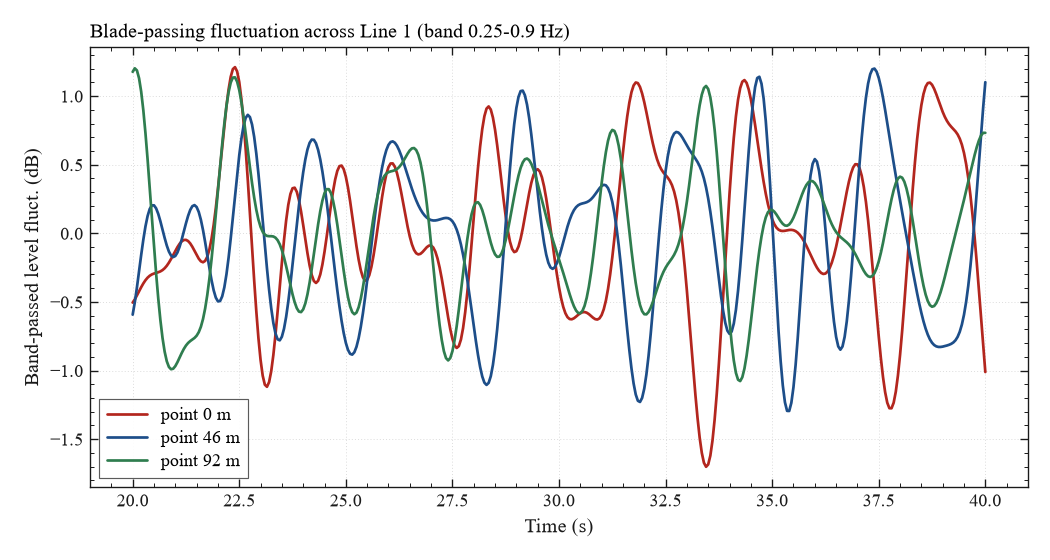}
  \caption{Blade-passing fluctuation of the level (\SIrange{0.25}{0.9}{Hz}) at the
  three points of Line~1 over \SI{20}{s}.}
  \label{fig:seq}
\end{figure}

Band-passing $L_A(t)$ around $f_{\mathrm{BPF}}$ isolates the blade-passing
modulation at each point. Along Line~1 the three points fluctuate at the blade-passing period
($\sim$\SI{2.1}{s}) but \emph{not in phase}: the peak arrives first at the
tower-foot point and then propagates outward (Fig.~\ref{fig:seq}). The
cross-correlation lag of the band-passed envelope is \SI{0.50}{s} for the
\SI{46}{m} point and \SI{0.70}{s} for the \SI{92}{m} point relative to the
tower-foot point (to within the \SI{0.05}{s} step of the level series)---a
monotonic progression amounting to $0.24$--$0.33$ of the
blade-passing period. The same order, from the tower outward,
is found on \emph{all four lines and in both \SI{10}{min}
windows}: the lags are uniformly positive and increase
with along-array distance (\SIrange{0.30}{0.55}{s} at \SI{46}{m},
\SIrange{0.65}{0.95}{s} at \SI{92}{m}), confirming that the effect comes from the rotation of the rotor and is not
an artefact of one line
or one operating point. In other words, the instantaneous level maximum
\emph{travels} across the footprint once per
blade passage, following the position of the blade that emits it. A
single-point measurement averages this pattern away.

The outward direction of travel also shows that the grid lies under the
ascending blades: a blade that has just passed its lowest position swings out
over the grid, whereas on the descending side the maximum would travel toward
the tower.

\subsubsection{Spatial map of modulation depth}
\begin{figure}[t]
  \centering
  \includegraphics[width=0.72\linewidth]{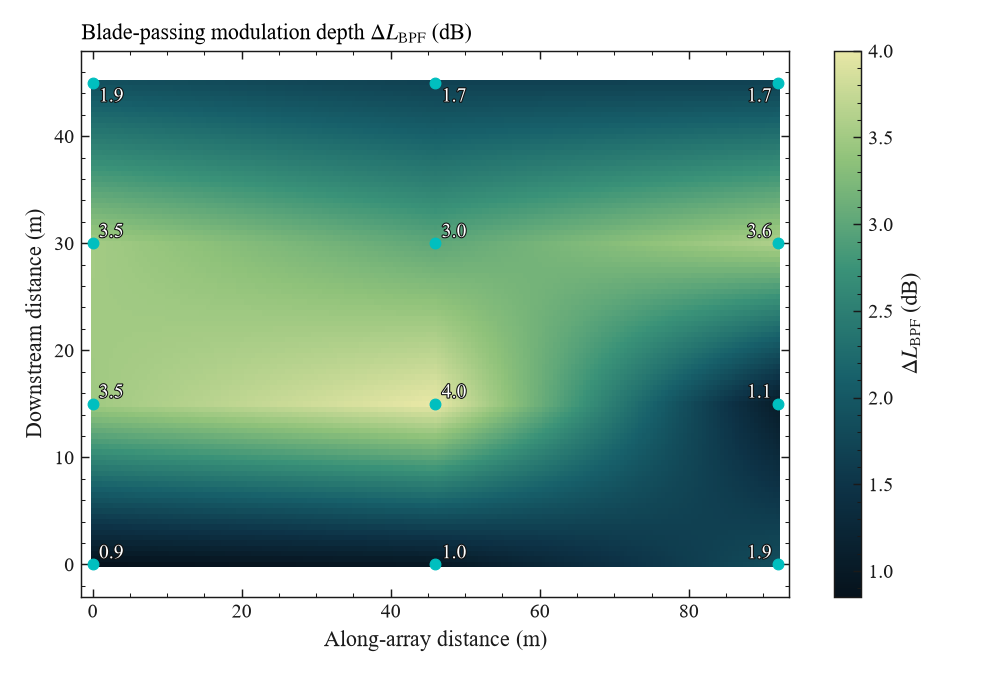}
  \caption{Blade-passing modulation depth $\Delta L_{\mathrm{BPF}}$
  (Eq.~\eqref{eq:amdepth}) across the \SI{2}{MW} grid.}
  \label{fig:amdepth}
\end{figure}

We quantify the blade-passing amplitude modulation at each microphone from
its level time series $L(t_m)$---the short-time A-weighted level of
Eq.~\eqref{eq:Lt}, here on \SI{100}{ms} frames with \SI{50}{\percent}
overlap over \SIrange{20}{1000}{Hz}, with the frames removed as
non-turbine sound (Section~\ref{sec:despike}) bridged by linear
interpolation. Over a steady \SI{30}{s} block the slow gust trend is removed with a
second-order polynomial fit,
$\delta L(t)=L(t)-L_{\mathrm{trend}}(t)$, and the blade-passing fluctuation is
reconstructed from the fundamental $f_{\mathrm{BPF}}=Bn/60$ ($B=3$ blades) and
its first two harmonics,
\begin{equation}\label{eq:ammod}
m(t)=\sum_{h=1}^{3} a_h\cos\!\big(2\pi h f_{\mathrm{BPF}}t+\varphi_h\big),
\end{equation}
where $(a_h,\varphi_h)$ are the discrete-Fourier amplitude and phase of
$\delta L$ at $h f_{\mathrm{BPF}}$, the fundamental being the spectral peak of
$\delta L$ in \SIrange{0.25}{0.9}{Hz}. The modulation depth is the
peak-to-trough of this periodic waveform,
\begin{equation}\label{eq:amdepth}
\Delta L_{\mathrm{BPF}}=\max_t m(t)-\min_t m(t).
\end{equation}
The
resulting map (Fig.~\ref{fig:amdepth}) is spatially structured:
$\Delta L_{\mathrm{BPF}}$ peaks at \SIrange{3.5}{4.0}{dB} on the inner lines
(Lines~2--3), is weakest ($\lesssim\SI{1}{dB}$) at the rotor-plane points of
Line~1 (\SI{0}{m} and \SI{46}{m}) and at the far point of Line~2, and
decreases toward the downstream line (\SIrange{1.7}{1.9}{dB} on Line~4). Removing the non-turbine sound (Section~\ref{sec:despike}) changes this map
at one point only: at the far point of Line~2 the periodic impulsive artefact
of the instrument had raised $\Delta L_{\mathrm{BPF}}$ from \SI{1.1}{dB}
to \SI{2.2}{dB}. The values lie
within the $\le\SI{6}{dB}$ peak-to-trough range reported for normal AM driven
by TE-noise directivity and convective amplification
\cite{oerlemans2009,iea39}.

\paragraph{Inflow as a second modulator} The blade-passing modulation is set
in \emph{period} by blade passage, but its \emph{depth} is shaped by the
inflow: vertical wind shear imposes a once-per-revolution variation of the
blade angle of attack, and
turbulence in the inflow adds a random component---both known to strengthen
amplitude modulation \cite{vandenberg2006,iea39}. The lidar shows the two
windows differed sharply in exactly these quantities (Fig.~\ref{fig:wind}b,c):
near-uniform, moderately turbulent inflow at 15:50 (Lines~1--2;
$\alpha\approx0$, TI~$\sim$\SI{15}{\percent}) versus a sheared evening
profile with strong upper-rotor shear and a hub-height turbulence peak at
18:40 (Lines~3--4; $\alpha\approx0.24$, TI up to $\sim$\SI{21}{\percent} at
hub). The evening inflow is therefore expected to enhance modulation on
Lines~3--4. That $\Delta L_{\mathrm{BPF}}$ nonetheless peaks on the inner
lines spanning \emph{both} windows indicates that geometry (source
directivity and grid position relative to the rotor) sets the overall
spatial pattern, with the difference in inflow as a second, smaller effect; separating the
two is the aim of a dedicated
operating-point campaign (Section~\ref{sec:future}).

\subsubsection{The footprint over one blade-passing period}
\begin{figure}[t]
  \centering
  \includegraphics[width=\linewidth]{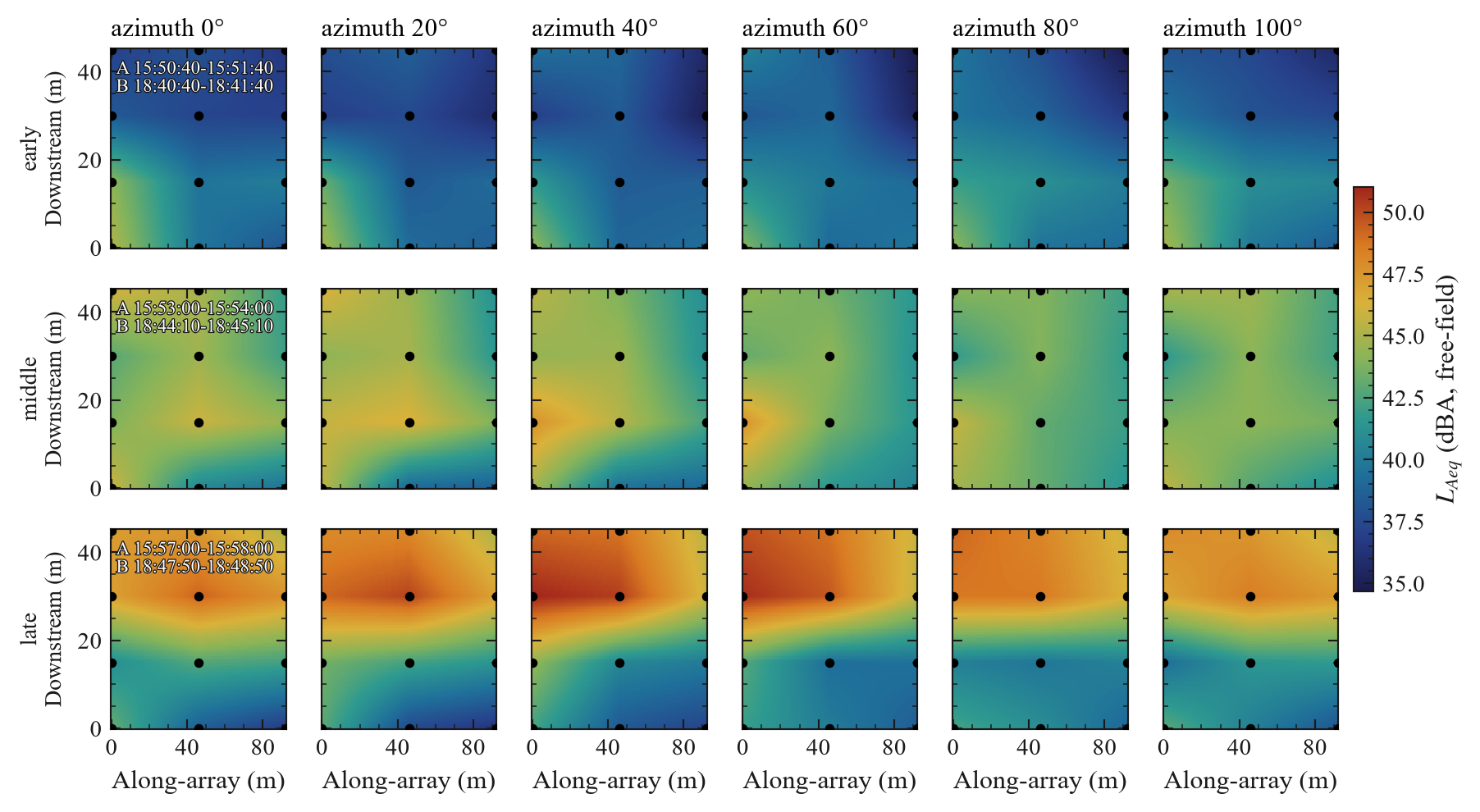}
  \caption{Footprint over one blade-passing period (\SI{120}{\degree} of rotor
  rotation) in three time segments (rows): $L_{Aeq}$ at six rotor azimuths in \SI{20}{\degree}
  steps. Markers are the microphones.}
  \label{fig:bladeseq}
\end{figure}

The travelling maximum of Fig.~\ref{fig:seq} and the modulation map of
Fig.~\ref{fig:amdepth} are most directly appreciated as a \emph{moving
footprint}. Combining the two---the mean level at each
microphone plus the measured blade-passing modulation (its amplitude
$A_i$ and phase $\phi_i$ recovered from the spectral line of the short-time
level at $f_{\mathrm{BPF}}$)---we reconstruct the footprint through one
blade-passing period (Fig.~\ref{fig:bladeseq}). For a three-bladed rotor the
footprint repeats every blade passage, i.e.\ every $\SI{120}{\degree}$ of
rotor rotation, so each row of six panels spans a single period at
\SI{20}{\degree} steps of rotor azimuth (not a full revolution, which would
merely repeat the pattern three times). We show three time segments---early,
middle and late within the two recordings (clock times annotated)---at the
\emph{actual} level of each segment, with no tip-speed normalisation, so the
operating-point evolution is visible: the levels rise from the early to the
late segment, most strongly on the downstream (Lines~3--4, 18:40) half of the
grid as the rotor speed increases. Because the four lines come from two recordings,
the inter-window phase is fixed by requiring the observed downstream travel
($\sim\!\SI{16}{\degree/m}$) to be continuous between them, so the panels are
blade-phase \emph{composites} rather than literal simultaneous frames. Within
each segment the level rises and falls at $f_{\mathrm{BPF}}$ by up to
\SIrange{3}{5}{dB} peak-to-peak at the most strongly modulated points (early
to late segment), with the instantaneous loudest region
moving across the grid as the blade descends---a ground-level image of the
rotating source---while the underlying downstream-biased structure
(Fig.~\ref{fig:leqscada}a) persists across all segments and phases.

\subsection{Two-sided stations under the 7.15 MW turbine}\label{sec:t7stations}
\subsubsection{Time-averaged footprint and left--right asymmetry}\label{sec:hdlevels}
\begin{figure}[t]
  \centering
  \includegraphics[width=\linewidth]{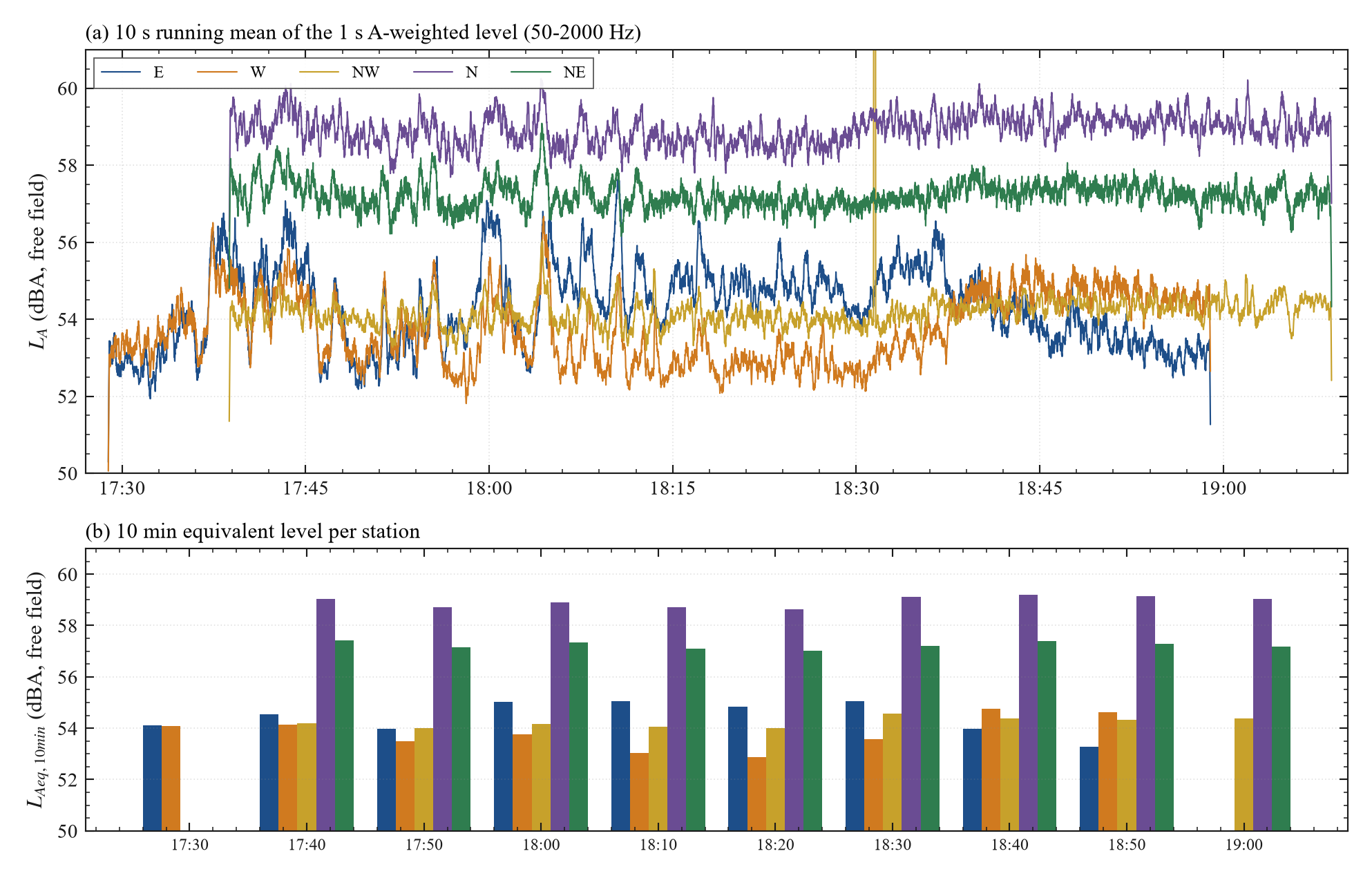}
  \caption{\SI{7.15}{MW} turbine: (a)~\SI{10}{s} running mean of the A-weighted level
  (\SIrange{50}{2000}{Hz}, free field) at the five stations; (b)~\SI{10}{min} equivalent levels.}
  \label{fig:hdlevels}
\end{figure}

Figure~\ref{fig:hdlevels} shows the A-weighted level of the five stations
(\SIrange{50}{2000}{Hz}, free field after the \SI{-6}{dB} ground-board
correction and the windscreen insertion-loss correction) over the \SI{100}{min}, and the \SI{10}{min} equivalent levels. The
record is stationary: the \SI{10}{min} $L_{Aeq}$ of every station stays within
\SI{\pm1}{dB} of its campaign mean, as expected for a rotor held at constant
speed. The removal of non-turbine sound (Section~\ref{sec:despike}) changes the
campaign-mean level of every station by at most \SI{0.03}{dB} (at most
\SI{0.3}{\percent} of the record removed), so these records are essentially
free of non-turbine events. The campaign means are collected in
Table~\ref{tab:hdstations}. The levels at the five stations, \SIrange{53.8}{59.0}{dBA}, are
\SIrange{9}{20}{dB} above those at the twelve microphones of the \SI{2}{MW}
turbine (\SIrange{39.0}{44.6}{dBA}). Averaged over the microphones of each
campaign (on an energy basis), the difference is \SI{13.5}{dB}: the combined
effect of the larger rotor, the higher tip speed and the higher wind.

\begin{table}[t]
\centering
\caption{Stations of the \SI{7.15}{MW} campaign: position relative to the tower along the
rotor plane ($x$, positive toward the descending-blade side) and downstream of it ($y$), as in
Fig.~\ref{fig:hdlayout},
mean free-field $L_{Aeq}$ (\SIrange{50}{2000}{Hz}), standard deviation (s.d.) of the \SI{1}{s}
level and median modulation depth.}
\label{tab:hdstations}
\small
\begin{tabular}{llcccccc}
\toprule
Station & Line & Blade side & $x$ (m) & $y$ (m) & $L_{Aeq}$ (dBA) & s.d.\ (dB) & $\Delta L_{\mathrm{BPF}}$ (dB)\\
\midrule
E  & rotor plane & descending & $+110$ & $+10$ & 54.5 & 1.4 & 2.2\\
W  & rotor plane & ascending  & $-110$ & $-11$ & 53.8 & 1.5 & 2.5\\
NW & downstream  & ascending  & $-115$ & $+52$ & 54.2 & 0.7 & 1.0\\
N  & downstream  & centre     & $-5$   & $+62$ & 59.0 & 1.1 & 2.0\\
NE & downstream  & descending & $+105$ & $+73$ & 57.2 & 1.4 & 3.7\\
\bottomrule
\end{tabular}
\end{table}

\begin{figure}[t]
  \centering
  \includegraphics[width=\linewidth]{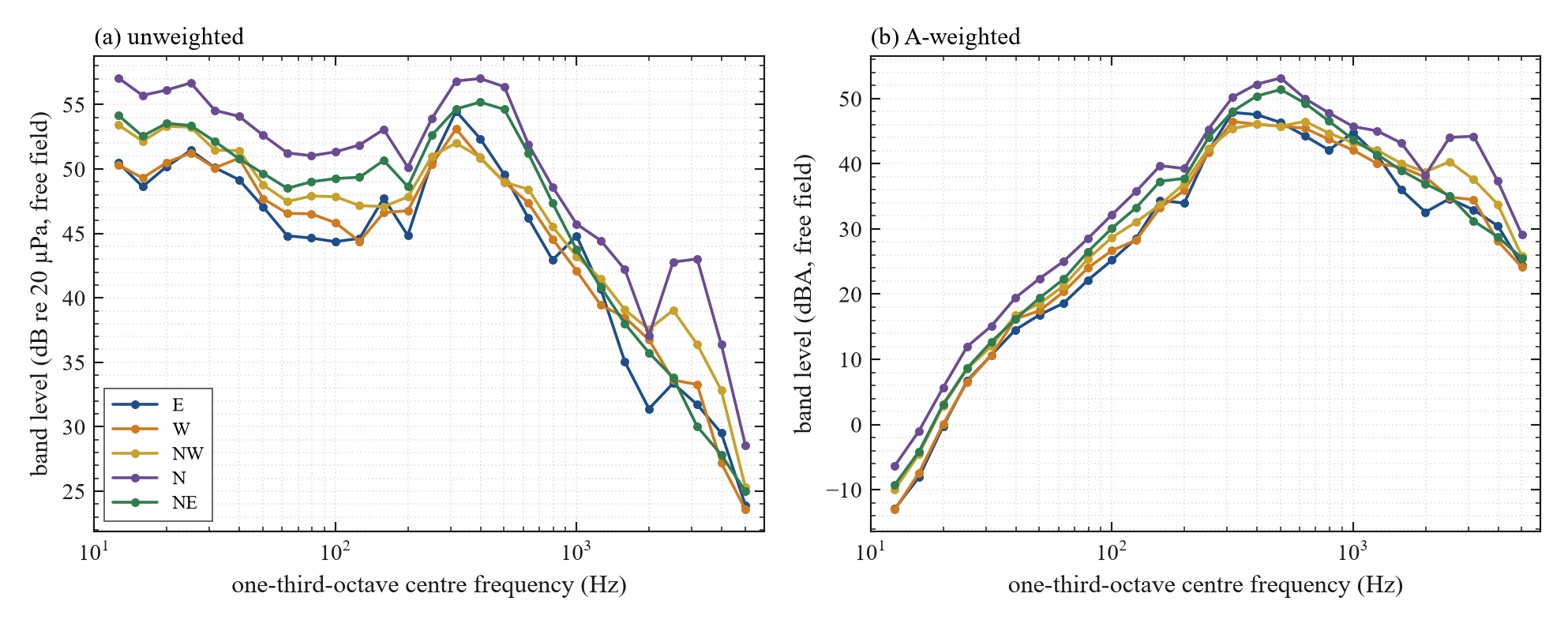}
  \caption{\SI{7.15}{MW} turbine:  campaign-mean one-third-octave spectra of the five
  stations, free field, (a)~unweighted and (b)~A-weighted.}
  \label{fig:hdspectra}
\end{figure}

Three features of the footprint follow. First, the downstream growth found at the \SI{2}{MW} site is reproduced on the larger machine: the downstream centre station N
is \SI{4.8}{dB} louder than the mean of the two rotor-plane stations, and the
downstream line as a whole is \SI{1.6}{dB} louder than the rotor plane. Part of
this is geometric---N is the station closest to the lowest point of the
$0.8R$ source path (\SI{95}{m} against \SI{131}{m} for E and W, a
\SI{2.8}{dB} spreading difference)---but a rotating-source model with isotropic
sources accounts for only \SIrange{0.8}{1.8}{dB} of the \SI{4.8}{dB}
(Section~\ref{sec:hdmod}), the remainder being due to the stronger radiation of
trailing-edge noise toward the downwind side, already invoked for the \SI{2}{MW} turbine. Second, the footprint is
\emph{not} left--right symmetric. In the rotor plane the descending-blade
side is louder than the ascending side by only \SI{0.6}{dB}, within the
run-to-run scatter, but on the downstream line the station under the
descending blades (NE) is \SI{3.0}{dB} louder than its mirror image under the
ascending blades (NW). The asymmetry is therefore a property of the downwind
sector, toward which the trailing-edge noise of a blade moving downward and
toward the ground is mainly radiated, and not of the rotor plane. It is concentrated in the
\SIrange{315}{630}{Hz} bands, where NE exceeds NW by \SIrange{3}{6}{dB}
(outside them by only \SIrange{0.7}{1.1}{dB}). These bands also contain the
hump of the nacelle cooling fan, which the emission test records of this
unit show at the same level at all wind speeds, but the NE excess
is aerodynamic: the \SIrange{315}{630}{Hz} level at NE is modulated at the
blade-passing frequency by \SI{5.0}{dB}, more than any other band of that
station, against \SI{1.6}{dB} at NW, whereas a steady fan component could only
dilute the modulation. The downstream growth likewise does not depend on these
bands (without them N exceeds the mean of E and W by \SIrange{3.9}{4.1}{dB}). Third, the spectra of the
five stations (Fig.~\ref{fig:hdspectra}) share the shape seen at the \SI{2}{MW} site---a
broad maximum of the A-weighted level between \SI{250}{Hz} and \SI{1}{kHz}
and an unweighted spectrum that rises toward low frequency---with the
downstream centre station highest in every band from \SI{12}{Hz} to
\SI{5}{kHz}; a narrow component at \SI{160}{Hz} is present at all stations and
is most likely of mechanical or electrical origin, and the
\SIrange{250}{630}{Hz} part of the broad maximum also contains the hump of the
nacelle cooling fan.

\subsubsection{Blade-passing modulation at a fixed rotor speed}\label{sec:hdmod}
\begin{figure}[t]
  \centering
  \includegraphics[width=\linewidth]{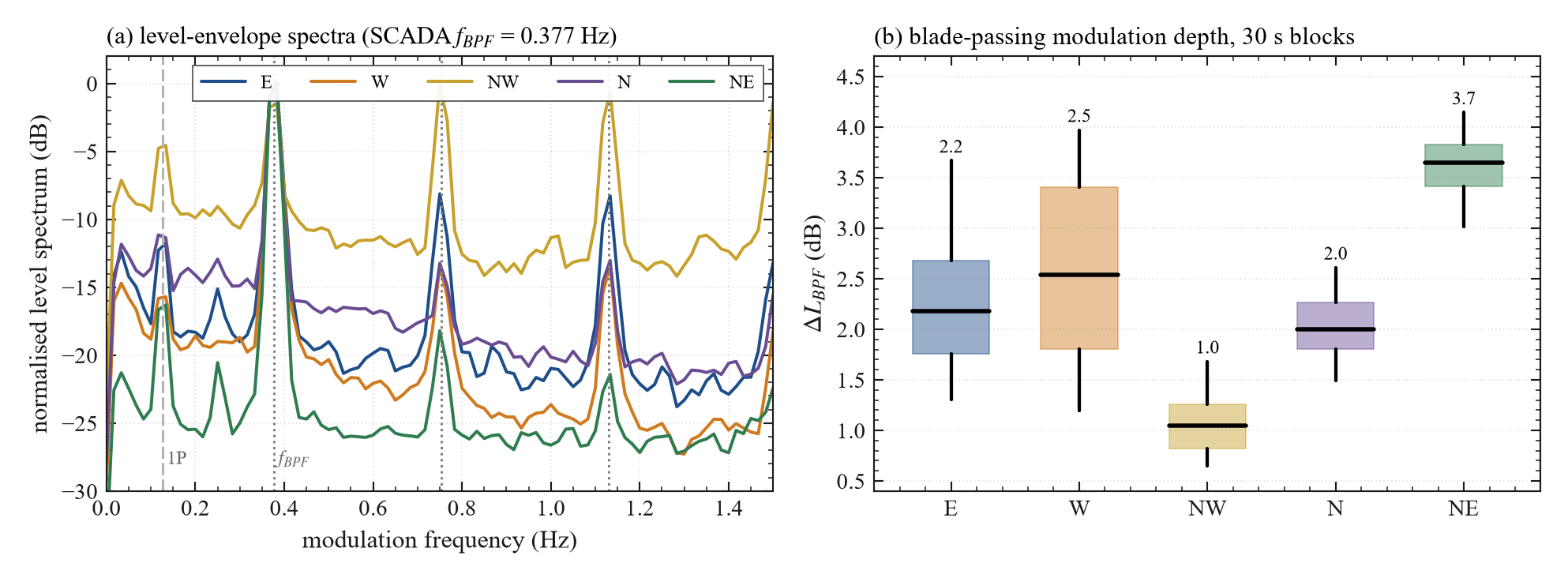}
  \caption{Blade-passing modulation at the \SI{7.15}{MW} turbine: (a)~level-envelope
  spectra of the five stations; (b)~modulation depth per \SI{30}{s} block (median, quartiles,
  5--95\,\% range).}
  \label{fig:hdmod}
\end{figure}

With the rotor speed fixed, the modulation spectra (Fig.~\ref{fig:hdmod}a;
each normalised to its peak at $f_{\mathrm{BPF}}$, with dotted lines at
$f_{\mathrm{BPF}}$ and its harmonics and a dashed line at the rotor frequency)
are as clean as the method allows: every station shows the fundamental at
the SCADA $f_{\mathrm{BPF}}$ with its second and third harmonics, and the
spectral peak of every \SI{30}{s} block of every station falls in the same
frequency bin (\SI{0.367\pm0.017}{Hz}) for the whole \SI{100}{min}. A weaker
line at the rotor frequency $n/60=\SI{0.126}{Hz}$ (``1P'') is also present,
strongest at NW, indicating that the three blades do not contribute
identically---a blade-to-blade difference, a small yaw misalignment or the
vertical shear can all produce it.

The modulation depth (Fig.~\ref{fig:hdmod}b, Table~\ref{tab:hdstations}) varies between the stations in the same way as the mean level. Its median is \SIrange{2.0}{2.5}{dB}
at E, W and N, \SI{3.7}{dB} at NE and only \SI{1.0}{dB} at NW: the station
under the descending blades on the downstream line is the most strongly
modulated and its mirror image under the ascending blades the least
(\SI{3.7}{dB} against \SI{1.0}{dB}). The same station that is \SI{3}{dB} louder is thus also the one
whose level is modulated most strongly, which is exactly what the normal-AM
mechanism predicts---the modulation is produced by the blade moving downward
and toward the observer, and is weak where the blade moves away and upward
\cite{oerlemans2009}. The values are within the range measured at the \SI{2}{MW} site
(\SIrange{0.9}{4.0}{dB}) despite the $\approx$\SI{13}{dB} higher level.

\begin{figure}[t]
  \centering
  \includegraphics[width=0.9\linewidth]{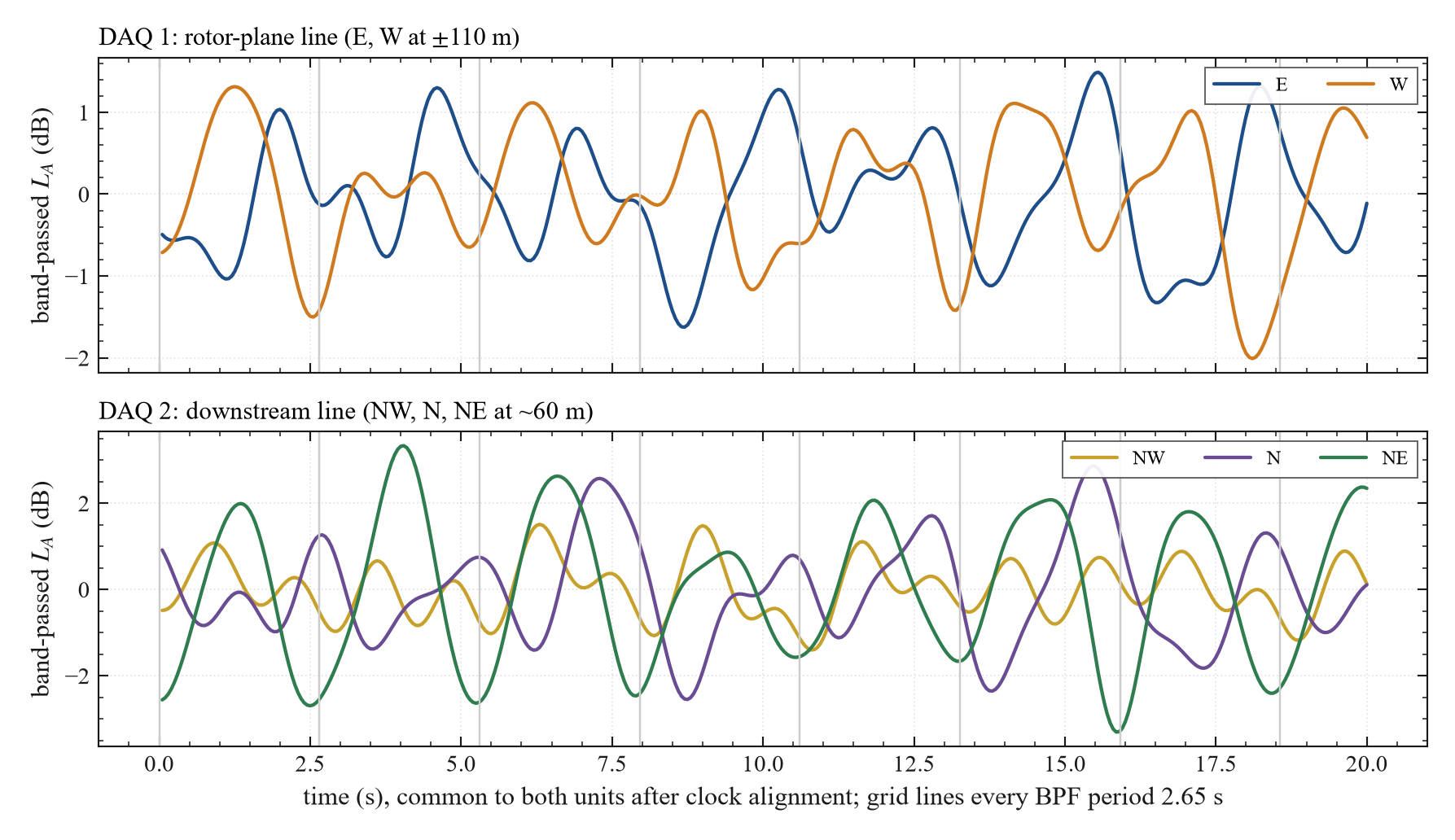}
  \caption{Blade-passing fluctuation of the level (\SIrange{0.12}{0.9}{Hz}) over
  \SI{20}{s} at the rotor-plane stations (top) and the downstream stations (bottom) of the
  \SI{7.15}{MW} turbine, on a common time axis.}
  \label{fig:hdseq}
\end{figure}

With the two acquisition units aligned (Section~\ref{sec:instruments}), the
times at which the level maximum reaches the five stations can be compared
(Fig.~\ref{fig:hdseq}; the vertical lines are one blade-passing period,
\SI{2.65}{s}, apart). Within each blade-passing period the maximum appears
first at E and N together, a little more than half a period later at W and NW,
and shortly afterwards at NE. The two stations in the rotor plane therefore
alternate: when the level is highest under the descending blades (E) it is
near its lowest under the ascending blades (W), and about half a period later
the reverse holds. The timing of station NW is the least certain, because the level there
changes least as the blades pass.

\paragraph{Comparison with a rotating-source model} To see how much of this
follows simply from the rotation of the blades, we used the simplest possible
model: three independent sources at $0.8R$ that rotate at the measured
speed and radiate equally in all directions, with and without the convective
amplification $(1-M_r)^{-4}$ of a source that approaches the observer
($M=0.20$ at $0.8R$). Table~\ref{tab:hdmodel} compares its levels and
modulation depths with the measurements. The times at which the model level
peaks at the five stations were computed with the convective amplification and
the travel time of the sound.

The model explains part of the timing. The two possible directions of rotation
give opposite orders of arrival. The measured order is the one that belongs to
the actual direction of rotation, in which the blades move downward on the
side of stations E and NE. With that direction the model reproduces the timing
among E, W and NW (to within about \SI{0.15}{s}) and between N and NE (to
within \SI{0.02}{s}). It does not reproduce when N and
NE peak relative to the other three stations: both reach their maximum about
\SI{0.8}{s}, or \SI{36}{\degree} of rotor rotation, earlier than predicted,
while the blade is still moving downward through roughly the horizontal
position. This agrees with the finding that the noise received on the ground is
produced mainly while the blades move downward
\cite{oerlemans2007,oerlemans2009}.

The model explains little of the levels. Its modulation depths
(\SIrange{1.5}{2.1}{dB} with convective amplification) match those at E, W and
N. But the model is symmetric about the wind direction, so it cannot give the
\SI{3}{dB} difference in level and the difference in modulation depth
(\SI{3.7}{dB} against \SI{1.0}{dB}) between NE and NW, and it gives at most \SI{1.8}{dB} of the \SI{4.8}{dB} by
which N exceeds the rotor-plane stations. The early maxima at N and NE, the
downwind excess and its asymmetry therefore do not follow from the rotation
alone; they come from the directivity of trailing-edge noise.

\begin{table}[t]
\centering
\caption{Rotating-source model against the \SI{7.15}{MW} measurements: levels
relative to station E and modulation depths. ``Isotropic'': spherical spreading only;
``+ convective'': with $(1-M_r)^{-4}$.}
\label{tab:hdmodel}
\small
\begin{tabular}{lccccc}
\toprule
 & E & W & NW & N & NE\\
\midrule
Level rel.\ E, measured (dB) & 0 & $-0.6$ & $-0.2$ & $+4.5$ & $+2.8$\\
Level rel.\ E, isotropic (dB) & 0 & 0.0 & $-0.6$ & $+0.9$ & $-0.8$\\
Level rel.\ E, + convective (dB) & 0 & 0.0 & $-0.7$ & $+0.8$ & $-1.0$\\
$\Delta L_{\mathrm{BPF}}$, measured (dB) & 2.2 & 2.5 & 1.0 & 2.0 & 3.7\\
$\Delta L_{\mathrm{BPF}}$, isotropic (dB) & 1.6 & 1.6 & 1.2 & 1.7 & 1.0\\
$\Delta L_{\mathrm{BPF}}$, + convective (dB) & 2.1 & 2.1 & 1.7 & 2.1 & 1.5\\
\bottomrule
\end{tabular}
\end{table}

\subsection{What the two campaigns establish together}
The two turbines differ by a factor of $3.6$ in rated power, $1.8$ in rotor
diameter and \SI{26}{m/s} in tip speed, and were measured under different
inflow and operating conditions, yet they agree on every qualitative feature:
the time-averaged broadband level grows downstream of the rotor plane and is
not maximal under the rotor; the level envelope is locked to $f_{\mathrm{BPF}}$
with harmonics; the modulation depth is a few decibels and varies systematically with position; and the instantaneous maximum travels with the blade. The \SI{7.15}{MW} campaign adds what the \SI{2}{MW} campaign could not provide: a simultaneous, two-sided record that shows the
footprint to be laterally asymmetric in the downwind sector (\SI{3}{dB} in
level, and \SI{3.7}{dB} against \SI{1.0}{dB} in modulation depth, between the
descending- and ascending-blade sides), and the phase relations between all five stations, which
a rotating-source model reproduces in the rotor plane and on the
ascending-blade side but not at the centre and descending-side downstream
stations. Where the \SI{2}{MW} campaign sampled the footprint inside
the rotor radius at low wind, the \SI{7.15}{MW} campaign samples the edge of the surface area
through which the noise of a machine at rated speed would enter the sea, which is the configuration relevant to the
underwater estimate of the next section.

\section{Air-to-water transmission and underwater exposure}\label{sec:marine}
Offshore, the aerodynamic noise characterised above becomes an elevated
source above the sea surface. Botero-Bol\'{i}var et al.\ \cite{botero2026}
quantified its underwater footprint for \SIrange{5}{22}{MW} turbines with a
blade-element-momentum and Amiet source model and plane-wave transmission
across the interface, and found single-turbine levels above the hearing
threshold of low-frequency cetaceans over \SIrange{0.1}{1}{kHz}; ray-tracing
models that resolve a wave-shaped interface, seabed reflections and
turbine-wake refraction show that realistic sea states and seabed reflections
raise downstream levels further \cite{sun_airwater,sun_dg}. This section takes
the measured footprints as the sound arriving at a flat sea surface. It
summarises the transmission model (Section~\ref{sec:uwmodel}), gives the
underwater levels beneath the two measured turbines without and with
reflections from a sand seabed (Section~\ref{sec:uwmeasured}), and compares
them with the hearing thresholds of marine animals
(Section~\ref{sec:uwhearing}).

\subsection{Transmission model}\label{sec:uwmodel}
A flat sea surface reflects almost all airborne sound. Only sound that arrives
within $\theta_c=\arcsin(c_a/c_w)\approx\SI{13.1}{\degree}$ of the vertical
(sound speeds $c_a=\SI{340}{m/s}$ in air and $c_w=\SI{1500}{m/s}$ in water)
passes into the water \cite{urick,hudimac1957,pierce2019}, as shown in Fig.~\ref{fig:snellcone}. For a source at hub
height this sound crosses the surface inside a circle around the tower with a
radius of \SI{34}{m} for the \SI{2}{MW} and \SI{37}{m} for the \SI{7.15}{MW}
turbine. The sound measured on the ground beneath the rotor is therefore the
part of the turbine noise that would enter the sea.

We follow our two earlier studies
\cite{sun_airwater,sun_dg}, which describe and validate the air-to-water
transmission method; only the set-up is given here. The rotor is replaced by a point source at hub height
(\SI{145}{m} and \SI{160}{m}) above a flat sea, and the sound field in the
water is computed with our ray solver STRAWTS in the one-third-octave bands from \SI{20}{Hz} to
\SI{2}{kHz}. The water is \SI{30}{m} deep, a typical depth for bottom-fixed
offshore turbines. Two seabeds are compared: one that absorbs all sound, so
that only the sound coming directly from the surface remains, and a sand
seabed (compressional and shear speeds \SI{1700}{m/s} and \SI{250}{m/s},
density \SI{1900}{kg/m^3}), which reflects sound back into the water. Without
seabed reflection the solver agrees with the closed-form ray solution of
Hudimac and Pierce \cite{hudimac1957,pierce2019} to \SI{0.03}{dB} on average;
the largest difference, \SI{0.9}{dB}, occurs at the edge of the region that
the direct sound reaches.

In each band the strength of the source is set so that the level it produces
at the sea surface equals the measured free-field, unweighted level, and the
result is referred to \SI{1}{\micro\pascal} (\SI{26}{dB} above the level re
\SI{20}{\micro\pascal}). For the \SI{2}{MW} turbine the levels of the
tower-side microphones of the four lines are used, interpolated over their
distance from the tower (\SIrange{0}{45}{m}). For the \SI{7.15}{MW} turbine the
level of station~N, the station nearest the tower, is taken as uniform. The tones of the drivetrain are kept, because the turbine
radiates them into the water as well; only sound that does not come from the
turbine is removed (Section~\ref{sec:despike}). Bands above \SI{2}{kHz} are
left out: there the measured levels are low and differ between neighbouring
microphones in a way that points to local sources such as insects and birds,
and the sampling rate of \SI{10}{kHz} ends the records below \SI{5}{kHz} in
any case. Each band is computed at its centre frequency. With the sand
seabed the direct and the reflected sound interfere, so the levels are
averaged in energy over \SI{10}{m} of distance, as in our earlier studies.

\subsection{Underwater levels beneath the two turbines}\label{sec:uwmeasured}
\begin{figure}[t]
  \centering
  \includegraphics[width=\linewidth]{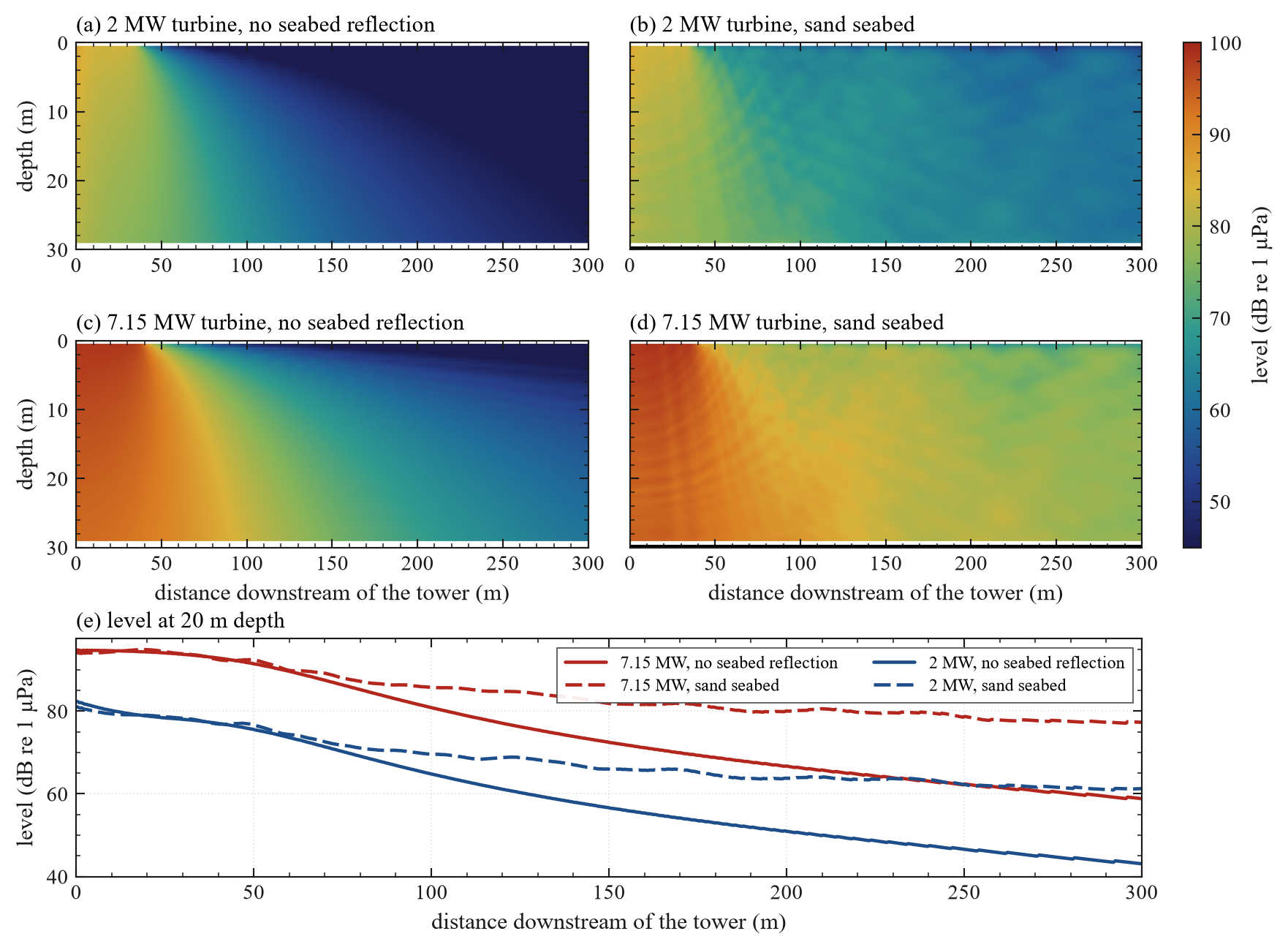}
  \caption{Underwater level (\SIrange{20}{2000}{Hz}) downstream of the two turbines in
  \SI{30}{m} of water under a flat sea: (a,~c)~without seabed reflection; (b,~d)~with a
  sand seabed; (e)~level at \SI{20}{m} depth.}
  \label{fig:uwmaps}
\end{figure}

Figure~\ref{fig:uwmaps} shows the level of the \SIrange{20}{2000}{Hz} band in
the vertical plane downstream of the tower, and Table~\ref{tab:uwd1} lists it
at selected positions. Without seabed reflection (Fig.~\ref{fig:uwmaps}a,c)
the sound fills a wedge-shaped region below the circle through which it
enters (Fig.~\ref{fig:snellcone}). Toward the edge of this region the rays in the water become almost
horizontal and spread out, so the level falls gradually with distance instead
of ending in a sharp shadow. Beneath the tower at \SI{10}{m} depth the level
is \SI{84}{dB} re \SI{1}{\micro\pascal} for the \SI{2}{MW} turbine and
\SI{96}{dB} for the \SI{7.15}{MW} turbine. At \SI{20}{m} depth it is
\SIrange{14}{18}{dB} lower \SI{100}{m} downstream and about \SI{30}{dB} lower
at \SI{200}{m}. The levels of the \SI{7.15}{MW} turbine are
\SIrange{12}{16}{dB} above those of the \SI{2}{MW} turbine, as the levels
measured on the ground are.

The sand seabed (Fig.~\ref{fig:uwmaps}b,d) changes the level by only about
\SI{1}{dB} within \SI{50}{m} of the tower, where the direct sound dominates.
Farther out, sound reflected back and forth between the seabed and the
surface reaches the region where the direct sound is weak. At \SI{20}{m}
depth it raises the level by about \SI{2}{dB} at \SIrange{50}{100}{m},
\SI{10}{dB} at \SIrange{100}{200}{m} and \SI{16}{dB} at
\SIrange{200}{300}{m}, for both turbines (Fig.~\ref{fig:uwmaps}e). At
\SI{300}{m} the level of the \SI{7.15}{MW} turbine is then still \SI{77}{dB},
against \SI{59}{dB} without seabed reflection. Nearer the surface, where the
direct sound is weakest, the increase is larger still.

Note that these values are for a flat sea; surface waves raise the downstream levels
further \cite{sun_airwater,sun_dg}. The levels of the \SI{7.15}{MW} turbine
lie in the range that the source-model study of \cite{botero2026} reports for
\SIrange{5}{22}{MW} turbines.

\begin{table}[t]
\centering
\caption{Underwater level (\SIrange{20}{2000}{Hz}, dB re \SI{1}{\micro\pascal}) in
\SI{30}{m} of water under a flat sea, at distance $x$ downstream of the tower, without
seabed reflection and with a sand seabed.}
\label{tab:uwd1}
\small
\begin{tabular}{cccccc}
\toprule
 & & \multicolumn{2}{c}{\SI{2}{MW}} & \multicolumn{2}{c}{\SI{7.15}{MW}}\\
$x$ (m) & depth (m) & no reflection & sand & no reflection & sand\\
\midrule
0 & 10 & 84.1 & 83.1 & 96.3 & 95.6\\
0 & 20 & 82.4 & 81.1 & 94.8 & 94.1\\
50 & 20 & 75.6 & 76.7 & 91.5 & 92.4\\
100 & 20 & 64.8 & 69.6 & 80.8 & 85.8\\
150 & 20 & 56.6 & 66.0 & 72.5 & 81.9\\
200 & 20 & 51.0 & 63.8 & 66.7 & 80.0\\
250 & 20 & 46.6 & 62.2 & 62.4 & 78.7\\
300 & 20 & 43.1 & 61.3 & 58.8 & 77.3\\
\bottomrule
\end{tabular}
\end{table}

\subsection{Comparison with hearing thresholds}\label{sec:uwhearing}
\begin{figure}[t]
  \centering
  \includegraphics[width=\linewidth]{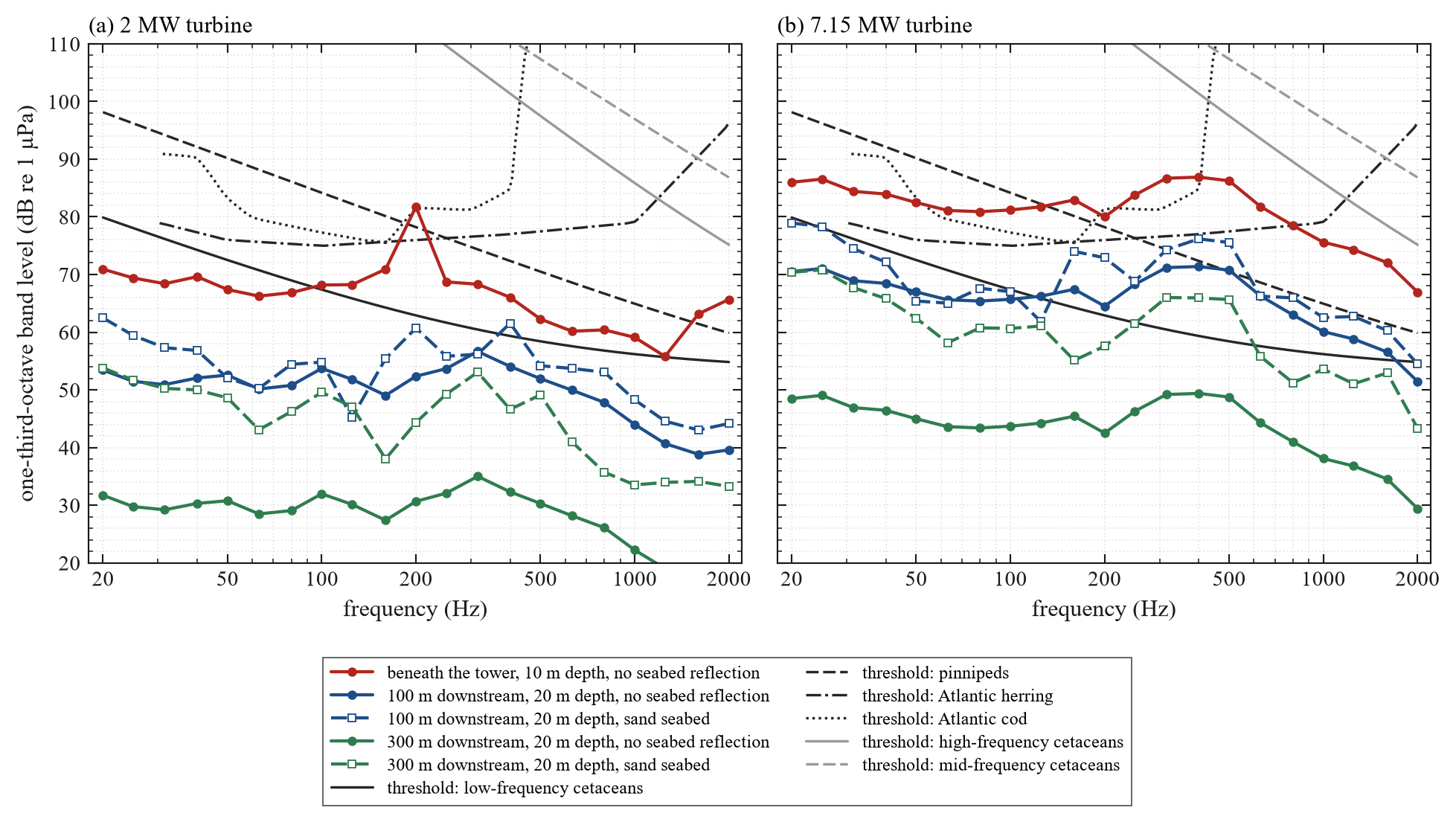}
  \caption{Underwater one-third-octave spectra at three positions for (a)~the \SI{2}{MW}
  and (b)~the \SI{7.15}{MW} turbine, without seabed reflection and with a sand seabed,
  and hearing thresholds of six groups of marine animals.}
  \label{fig:uwspectra}
\end{figure}

Figure~\ref{fig:uwspectra} compares the underwater one-third-octave spectra
with hearing thresholds, as in our earlier studies
\cite{sun_airwater,sun_dg}. For marine mammals we use the composite
audiograms of four hearing groups \cite{nmfs2018,southall2019,tougaard2021}:
low-frequency cetaceans (baleen whales), mid-frequency cetaceans
(dolphins), high-frequency cetaceans (porpoises) and phocid pinnipeds
(seals). For fishes we use the audiograms of Atlantic herring and Atlantic
cod \cite{herring_audiogram,cod_audiogram}. A band level above a threshold
means that the animal can probably hear the turbine in quiet surroundings.
It does not imply injury or disturbance, and natural and shipping noise
may mask the turbine sound \cite{erbe2016}.

Beneath the \SI{7.15}{MW} turbine (Fig.~\ref{fig:uwspectra}b), every band
from \SI{20}{Hz} to \SI{2}{kHz} lies above the threshold of low-frequency
cetaceans, by up to \SI{28}{dB} at \SI{500}{Hz}. The thresholds of seals,
herring and cod are also exceeded, by up to \SI{16}{dB}, \SI{10}{dB} and
\SI{7}{dB}, respectively. These margins are upper estimates, because the
input is the level of station N, the loudest station
(Section~\ref{sec:uwmodel}), and the bands below \SI{50}{Hz} may still
contain wind-induced pressure (Section~\ref{sec:limitations}). The
exceedance also extends downstream. At \SI{20}{m} depth and without seabed
reflection, the spectrum stays above the threshold in at least one band to
about \SI{180}{m} downstream for low-frequency cetaceans, \SI{100}{m} for
seals, \SI{75}{m} for herring and \SI{63}{m} for cod. With the sand seabed,
these distances grow to about \SI{220}{m} for seals, \SI{110}{m} for
herring and \SI{77}{m} for cod, and for low-frequency cetaceans to beyond
\SI{300}{m}, the end of the computed region, where the margin is still
\SI{7}{dB}.

Beneath the \SI{2}{MW} turbine (Fig.~\ref{fig:uwspectra}a) it is mainly the
two tones that stand out. The
drivetrain tone in the \SI{200}{Hz} band lies \SI{19}{dB} above the threshold
of low-frequency cetaceans and \SI{6}{dB} above that of herring, and the tone
near \SI{1.8}{kHz} lies \SI{6}{dB} above the threshold of seals. The
broadband part exceeds only the threshold of low-frequency cetaceans, by up to
\SI{8}{dB} between \SI{100}{Hz} and \SI{2}{kHz}, and no longer beyond about
\SI{80}{m} downstream (\SI{130}{m} with the sand seabed).

The thresholds of mid- and high-frequency cetaceans (grey lines in
Fig.~\ref{fig:uwspectra}) are not reached by either turbine: the spectra stay at least \SI{7}{dB} below them, coming closest at
\SI{1.6}{kHz} beneath the \SI{7.15}{MW} turbine. These animals hear best above
\SI{10}{kHz}, however, which is beyond the range of the present records, so
this result covers only the lower end of their hearing range. For the
fishes, the comparison is a first indication only, because many fishes sense
the motion of the water particles and not the sound pressure
\cite{popper2014}. Finally, the level in air fluctuates at the blade-passing
frequency (Section~\ref{sec:results}); if this fluctuation is preserved under
water, the turbine sound would be easier to detect than a steady sound of the
same level.

\section{Discussion}
\subsection{Mechanism of the footprint and implications for emission metrics}
The observations of Section~\ref{sec:results} fit together. The time-averaged
level differs by up to \SI{7.5}{dB} between the twelve positions of the
\SI{2}{MW} grid and is highest downstream (Section~\ref{sec:gyres},
Fig.~\ref{fig:leqscada}); the level fluctuates at $f_{\mathrm{BPF}}$; its
maximum travels across the ground; and the modulation depth varies
systematically with position. All of these are consistent with the established
normal-AM mechanism: the directivity of TE noise sends most of the sound of the
downward-moving blade toward the downwind side and convective amplification concentrates
the radiation toward the ground, so the ground-level maximum follows the
blade through its azimuth \cite{oerlemans2007,oerlemans2009,doolan2012}.
The same directivity, integrated over a rotor revolution, biases the
time-averaged footprint toward the downwind (downstream) lines rather than
the rotor plane, which is what the $L_{Aeq}$ map shows; downwind ground
refraction adds to this bias \cite{vandenberg2006}. The novelty here is
not the mechanism but its \emph{spatial resolution on the ground}: a dense
near-field grid makes the moving source observable as a moving footprint,
and the time lags between microphones, which are set by the motion of the
blades, give a further quantity against which prediction codes and propagation
models can be tested.

Two practical implications follow. First, single-position emission metrics
(IEC~61400--11) and point-source propagation (ISO~9613--2) cannot represent
this footprint; the choice of the single reference point can bias the
reported level by up to the measured \SIrange{5.6}{7.5}{dB} depending on its
along-array and downstream placement. Second, the data constitute a
spatially resolved validation target for source-and-propagation models that
otherwise rely on far-field point comparisons \cite{vandenberg2006,nrel2018}.

\subsection{From the turbine state to the underwater field}\label{sec:chain}
The surface measurement, the underwater estimate and the SCADA record are
three views of one process. \emph{(i)~Level.} Trailing-edge
intensity scales as $V_{\mathrm{tip}}^5$, so the \SI{1.9}{dB} tip-speed
offset between the two \SI{10}{min} windows (Table~\ref{tab:scada}) is a
change of source level; because the transmission through a flat sea surface does not depend on
frequency, the water inherits that offset essentially unchanged. More
generally, the free-field spectrum at the surface is the \emph{input} of the
underwater calculation, so the underwater level (Table~\ref{tab:uwd1})
follows the measured surface level decibel for decibel, shifted only by the
transmission at the surface and the spreading in the water.
\emph{(ii)~Time.} The rotor speed $n$ fixes $f_{\mathrm{BPF}}=3n/60$, the rate
at which the level maximum travels over the surface
(Section~\ref{sec:results}). Each blade can reach the water only through the
part of the surface that lies within \SI{13.1}{\degree} of the vertical below
it, so the area through which sound enters the water moves with the blades at
the same rate. How much of the modulation measured at the surface remains
under water depends on how the contributions of the three blades combine at
depth; this needs a calculation with moving sources and is left to a
follow-up paper. \emph{(iii)~Inflow.} The lidar shear and turbulence
(Fig.~\ref{fig:wind}) shape the modulation depth at the surface and therefore
also what is passed on to the water. In short, $V_{\mathrm{tip}}$ and the
inflow set the level, $n$ sets the modulation frequency, and the fixed
\SI{13.1}{\degree} cone sets the air-to-water offset.

\subsection{Limitations}\label{sec:limitations}
First, at the \SI{2}{MW} turbine the twelve microphone positions were not
recorded together: Lines~1--2 and Lines~3--4 were recorded in two different
\SI{10}{min} windows, at slightly different operating points
(Table~\ref{tab:scada}); we correct for this with a SCADA tip-speed
normalisation (Fig.~\ref{fig:leqscada}), but the \SI{1.9}{dB} offset
assumes a pure $V_{\mathrm{tip}}^5$ trailing-edge scaling and a constant
propagation path between windows---a full normalisation would evaluate a
source model at each SCADA state and carry the
per-frequency correction. Beyond tip speed, the lidar shows the two windows
also differed in inflow shear and turbulence (Fig.~\ref{fig:wind}b,c); these
alter the source spectrum and its modulation and are not removed by a single
tip-speed offset---a further reason that clean cross-window comparison
ultimately requires simultaneous acquisition of all channels; the second campaign (Section~\ref{sec:t7stations}) did this for five stations and found the
footprint stationary to \SI{\pm1}{dB} at constant rotor speed. Second, the \SI{2}{MW} grid covers only one side of the tower, the side where
the blades move upward. At the \SI{7.15}{MW} turbine, which was measured on
both sides, this is the quieter and less deeply modulated side downstream of
the rotor plane, by \SI{3}{dB} in level (Section~\ref{sec:t7stations}); the
\SI{2}{MW} levels may therefore understate the other side by a similar
amount. Third, although the
instrument chain, its calibration and the windscreen insertion loss are
documented (Section~\ref{sec:instruments}, combined level uncertainty
$\sim$\SI{0.3}{dB}), no turbine-shutdown ambient record was acquired. At the
moderate absolute levels reported here (\SIrange{39}{45}{dBA}) a residual ambient
contribution to $L_{Aeq}$ therefore cannot be excluded by measurement; the
procedure of Section~\ref{sec:despike} identifies non-turbine
sound by its character (impulsive, unrelated to the rotor-locked tone), not
against an ambient reference. At the \SI{2}{MW} site the boards lay in standing ripe wheat,
and the rustling of the crop in the wind is part of this unmeasured ambient
sound. We expect the crop to have had little effect on the turbine sound
itself, because the rotor stands more than about \SI{40}{\degree} above the
horizon at every station, so that the sound reaches the board from above the
crop. The
sub-\SI{20}{Hz} mean-square pressure at a ground board is known to contain
wind-induced, non-acoustic pressure fluctuations, so we do not attribute it to
turbine radiation. The A-weighted, \SIrange{50}{2000}{Hz} quantities on which
every conclusion of this paper rests are insensitive to that content, and the
$f_{\mathrm{BPF}}$-locked modulation, its SCADA-tracking peak and the
along-line phase progression are clearly produced by the turbine whatever the
ambient floor. A ``run--stop--run'' shutdown sequence
\cite{yan2026} in a future campaign would close this gap directly. Fourth, the modulation depth used here describes how much the level rises and
falls as the blades pass. It does not describe how annoying this fluctuation
is to people; studies of annoyance should use a metric developed for that
purpose \cite{iea39,acta2023}. Finally, the underwater levels depend on the in-air source level
(an onshore field test under-states an offshore turbine), on the water depth,
the sound-speed profile, the sea state and the seabed, and the tones found for
the \SI{2}{MW} machine are specific to its drivetrain and to the structural
resonance one of them excites. The ray method is least accurate in the lowest
bands, where the water depth is less than a wavelength, and it omits the
sound that enters the water outside the \SI{13.1}{\degree} cone and decays
within about a wavelength of the surface; for these a plane-wave
\cite{botero2026} or parabolic-equation model is complementary. The records
end at \SI{2}{kHz}, so the comparison with the hearing of dolphins and
porpoises covers only the lower end of their hearing range. A level above a
hearing threshold indicates that the sound is audible, not that it is
harmful.

\subsection{Future work}\label{sec:future}
Two directions follow naturally. First, an \emph{operating-point
campaign}---repeating the grid measurement across a matrix of wind speed,
rotor speed and pitch (Region~2 vs.\ Region~3)---would test whether the
modulation depth and the travelling-maximum speed scale with the tip-speed
ratio, and would exploit the concurrent lidar to separate normal from
turbulence-enhanced modulation. Second, extending the simultaneous two-sided acquisition of
Section~\ref{sec:t7stations} to a full twelve-channel grid with GPS-synchronised
units, extended downstream to the standard IEC~61400--11 reference position
and including a ``run--stop--run'' turbine-off background sequence
\cite{yan2026}, would remove the cross-window operating-point uncertainty
and separate turbine radiation from the ambient and wind-induced floor.

\section{Conclusions}

We have measured the airborne noise field on the ground beneath two
operating utility-scale turbines, a \SI{2}{MW} and a \SI{7.15}{MW}
machine. Offshore, this field is the sound that arrives at the sea surface
and the input of every air-to-water transmission model; to our knowledge it
had not been measured before. The main findings are the following.

\begin{enumerate}
\item The footprint is strongly non-uniform. Beneath the \SI{2}{MW} turbine
the SCADA-normalised $L_{Aeq}$ varies by \SI{7.5}{dB} over the
\SI{92}{m}$\times$\SI{45}{m} grid (\SIrange{39.0}{46.5}{dBA}, free field).
Its broadband part is lowest in the rotor plane and grows downstream, as
the directivity of trailing-edge noise predicts, and the \SI{7.15}{MW}
turbine shows the same growth. The rotor plane is nevertheless not quiet:
there the broadband level is only \SI{2.1}{dB} below the maximum of the
footprint. A single reference position, as in IEC~61400--11, can therefore
misstate the level by several decibels, and it does not sample the region
through which the sound would enter the sea.

\item The footprint moves with the blades. The level is modulated at the
blade-passing frequency, with depths of up to \SI{4.0}{dB} that vary
systematically with position, and its maximum travels across the ground
once per blade passage. At the \SI{7.15}{MW} turbine, the simultaneous
two-sided record shows a footprint that is symmetric in the rotor plane
(within \SI{0.6}{dB}) but not downstream, where the station under the
descending blades is \SI{3.0}{dB} louder and more deeply modulated
(\SI{3.7}{dB} against \SI{1.0}{dB}) than its mirror image. A rotating-source
model with isotropic sources reproduces part of the timing, but neither
this asymmetry nor most of the downstream excess, which therefore come from
the directivity of trailing-edge noise.

\item Tonal components matter close to the tower. A generator tone of the
direct-drive \SI{2}{MW} turbine, locked to the rotor speed
($f_t\approx400\,f_\mathrm{BPF}$), adds \SI{2.6}{dB} at the tower foot and
rises by \SIrange{15}{20}{dB} when its frequency crosses a structural
resonance near \SI{192}{Hz}.

\item Transmitted into \SI{30}{m} of water under a flat sea (using a numerical solver), the measured
levels give \SI{84}{dB} re \SI{1}{\micro\pascal} for the \SI{2}{MW}
turbine and up to \SI{96}{dB} for the \SI{7.15}{MW} turbine at \SI{10}{m}
depth beneath the tower; the second value is an upper estimate, because it
takes the loudest station as a uniform input. Beneath the larger turbine
the spectrum exceeds the hearing threshold of low-frequency cetaceans by
up to \SI{28}{dB}, and also those of seals, herring and cod; beneath the
smaller turbine mainly the generator tone in the \SI{200}{Hz} band and the
tone near \SI{1.8}{kHz} exceed thresholds. The thresholds of dolphins and
porpoises are not reached in the measured range up to \SI{2}{kHz}. A sand
seabed changes the level by about \SI{1}{dB} near the tower but raises it
by \SIrange{13}{18}{dB} \SIrange{200}{300}{m} downstream. Exceeding a
hearing threshold indicates audibility, not harm.
\end{enumerate}

The airborne path therefore depends strongly on turbine size. Beneath the
\SI{2}{MW} turbine at low wind, the transmitted broadband noise exceeds
only the threshold of low-frequency cetaceans, by at most \SI{8}{dB} and
within about \SI{80}{m} of the tower, so the airborne path of a turbine of
this size can be neglected except for its drivetrain tones. Beneath the
\SI{7.15}{MW} turbine at rated speed, the underwater levels are
\SIrange{12}{16}{dB} higher and exceed the thresholds of four of the six
groups of animals considered, so the airborne path is no longer negligible.
At this size, the tones of the drivetrain and the broadband aerodynamic
noise of the blades reach the water at comparable levels, and both must
be considered. 

Offshore turbines are now being installed at \SI{15}{MW}
and above, with larger rotors and higher tip speeds, and increasingly with
direct drive, which lowers the structure-borne drivetrain noise radiated by
the foundation. For these machines, the transmission of both drivetrain
and aerodynamic noise from air into water is likely to become a
significant part of the operational underwater noise. It should be
included in environmental assessments, and its models should be fed with
the spatial and temporal structure of the footprint rather than with a
single time-averaged level. Two questions remain open: whether the
blade-passing modulation survives under water, which requires a
calculation with moving sources, and how the footprint of a turbine at sea
compares with the onshore measurement used here, which requires
measurements beneath an operating offshore turbine.

\section*{CRediT authorship contribution statement}
\textbf{Zhenye Sun:} Conceptualization, Methodology, Software, Formal
analysis, Investigation, Data curation, Visualization, Writing -- original
draft, Writing -- review \& editing.
\textbf{Weijun Zhu:} Resources (access to the wind turbines), Software
(source-calculation tool), Writing -- review \& editing.
\textbf{Wen Zhong Shen:} Resources (measurement equipment), Writing --
review \& editing.
\textbf{Eoin King:} Resources, Writing -- review \& editing.
\textbf{Esteban Ferrer:} Conceptualization, Funding acquisition,
Supervision, Methodology, Software, Formal analysis, Project
administration, Writing -- review \& editing.

\section*{Declaration of competing interest}
The authors declare that they have no known competing financial interests or
personal relationships that could have appeared to influence the work
reported in this paper.

\section*{Funding}
This research has received funding from the European Union (ERC,
Off-coustics, project number 101086075). However, the views and opinions
expressed are those of the authors alone and do not necessarily reflect those of
the European Union or the European Research Council. Neither the European Union
nor the granting authority can be held responsible for them.
The work was also supported by the Sustainable Energy Authority of Ireland
(SEAI) under the National Energy Research, Development and Demonstration
Funding Programme 2022, project ASHORE (Assessment of Sound Propagation from
Offshore Wind Turbines).

\section*{Data and code availability}
The data and the processing scripts that support the findings of this study
are available from the corresponding author on reasonable request.

\end{document}